\documentclass[aps,prl,10pt,twocolumn,superscriptaddress,nofootinbib,floatfix]{revtex4-2}
\pdftrailerid{}
\usepackage{amsmath,amssymb}
\usepackage{graphicx}
\usepackage{booktabs}
\usepackage{siunitx}
\usepackage{xcolor}
\usepackage{tikz}
\usetikzlibrary{decorations.pathmorphing,decorations.markings,arrows.meta,shapes.geometric}
\usepackage[colorlinks=true,linkcolor=blue!60!black,citecolor=blue!60!black,urlcolor=blue!60!black]{hyperref}
\newcommand{\pinf}{p_\infty}
\newcommand{\CE}[1]{C_{E,#1}}
\newcommand{\Li}{\operatorname{Li}_2}
\newcommand{\Erad}[1]{E^{(#1)}_{\rm rad}}
\newcommand{\Jrad}[1]{J^{(#1)}_{\rm rad}}
\newcommand{\ELdyn}{(EL)^{(4)}_{\rm dyn}}
\newcommand{\sechead}[1]{\textit{#1}}
\newcommand{\emappendix}[1]{%
  \setcounter{equation}{0}%
  \renewcommand{\theequation}{#1\arabic{equation}}%
  \renewcommand{\theHequation}{EM#1.\arabic{equation}}%
}
\newcommand{\EM}[1]{\hyperlink{em:#1}{[EM-#1]}}
\newcommand{\emhead}[2]{%
  \par\medskip\noindent%
  \emappendix{#1}%
  \hypertarget{em:#1}{}%
  \sechead{#1. #2}---\ignorespaces
}

\begin{document}
\setcounter{secnumdepth}{1}

\title{Radiative Losses of Spinning Bodies at Fourth Post-Minkowskian Order}

\author{Taushif Ahmed}
\email{taushif.ahmed@ur.de}
\affiliation{Institute for Theoretical Physics, University of Regensburg, 93040 Regensburg, Germany}
\author{Syed Mehedi Hasan}
\email{syed-mehedi.hasan@ur.de}
\affiliation{Institute for Theoretical Physics, University of Regensburg, 93040 Regensburg, Germany}

\begin{abstract}
Gravitational-wave astronomy, now and with next-generation detectors, hinges on knowing how much energy and angular momentum spinning binaries radiate. We compute both losses in scattering at fourth post-Minkowskian order, exact in velocity and mass ratio, for aligned spins through quadratic order with general spin-induced quadrupoles. This goes beyond linear spin for energy and beyond zero spin for angular momentum. Reducing over half a million three-loop integrals with radiative cuts, we obtain closed analytic results in only six logarithmic and dilogarithmic functions. At low velocity, almost all of the losses quadratic in a single spin come from the spin-induced quadrupole, a direct imprint of the bodies' internal structure.
\end{abstract}
\maketitle

\section{Introduction}
Gravitational waves carry energy and angular momentum away from a compact binary, setting the pace at which its orbit shrinks and the phase that the signal accumulates over its many cycles. Since the first detection~\cite{LIGOScientific:2016aoc}, the LIGO-Virgo-KAGRA catalog has grown to 390 compact-binary candidates~\cite{LIGOScientific:2026gwtc5}, and GW250114 reached a network signal-to-noise ratio of 80~\cite{LVK:GW250114}. The Einstein Telescope, Cosmic Explorer and LISA~\cite{ET:2025xjr,Evans:2021gyd,LISA:2017pwj} will record far louder signals, which require substantially more accurate waveform models~\cite{Purrer:2019jcp,LISAWaveformWG:2023}; at such signal-to-noise ratios present models would bias the inferred parameters, including the spins of binary populations~\cite{Dhani:2024jja}. Spin also reveals what the bodies are: rotation deforms a body, and the resulting quadrupole is fixed by mass and spin for a Kerr black hole but depends on the equation of state for a neutron star~\cite{Poisson:1997ha,Krishnendu:2017shb,LIGOScientific:2021sio}.

Waveform models combine post-Newtonian (PN)~\cite{Blanchet:2013haa,Levi:2018nxp}, self-force~\cite{Barack:2018yvs} and numerical-relativity (NR)~\cite{Pretorius:2005gq} information within the effective-one-body (EOB) framework~\cite{Buonanno:1998gg}. The post-Minkowskian (PM) expansion in Newton's constant $G$~\cite{Westpfahl:1985tsl,Damour:2016gwp} is exact in velocity and is computed from the scattering of two bodies, with amplitude, effective-field-theory and worldline methods~\cite{Cheung:2018wkq,Kosower:2018adc,Bern:2019nnu,Kalin:2020mvi,Mogull:2020sak,DiVecchia:2023frv}. Scattering observables provide gauge-invariant input for EOB models of bound orbits~\cite{Buonanno:2024byg,Damour:2022ybd} and are tested against NR simulations of spinning encounters~\cite{Rettegno:2023ghr,Long:2025nmj}. The losses in an encounter are the dissipative input of such models, in which the spin-dependent flux is an important ingredient in the accuracy needed for the Einstein Telescope~\cite{Nagar:2024dzj}; for aligned spins they map to bound-orbit losses~\cite{Cho:2021arx}. They also change the deflection of the bodies: to first order in the losses, the correction to the scattering angle is~\cite{Bini:2012ji,Damour:2020tta,Manohar:2022dea,Jakobsen:2022zsx}
\begin{equation}
\theta_{\rm rad,1}=-\frac12\Big(\frac{\partial\theta}{\partial J}J_{\rm rad}+\frac{\partial\theta}{\partial E}E_{\rm rad}\Big),
\label{eq:linresp}
\end{equation}
where $\theta$ is the conservative angle and the derivatives hold the masses and spin lengths fixed, with $E$ fixed in $\partial/\partial J$ and the total angular momentum $J$ fixed in $\partial/\partial E$~\cite{Jakobsen:2023hig,PRL1}. The LISA waveform white paper lists higher-order PM scattering with spin, and a dissipative sector as accurate as the conservative one, among its priorities~\cite{LISAWaveformWG:2023}.

The conservative scattering angle of nonspinning bodies is known at $\mathcal O(G^4)$~\cite{Bern:2021dqo,Bern:2021yeh,Dlapa:2021vgp} and, through second order in the mass ratio, at $\mathcal O(G^5)$~\cite{Driesse:2024xad,Driesse:2026qiz} (the second order with a proposed conservative prescription; see also Ref.~\cite{Bern:2025zno}); with spin it is known at $\mathcal O(G^4)$ through linear order~\cite{Jakobsen:2023ndj,Jakobsen:2023hig} and, for aligned spins, through quadratic order~\cite{PRL1}. The radiated energy is known at $\mathcal O(G^3)$~\cite{Herrmann:2021lqe,DiVecchia:2021bdo} and $\mathcal O(G^4)$~\cite{Dlapa:2022lmu,Jakobsen:2023hig} and, at first order in the mass ratio, at $\mathcal O(G^5)$~\cite{Driesse:2024feo}. The angular momentum is harder. Zero-frequency gravitons, the permanent change of the static field of the deflected bodies, carry part of it from $\mathcal O(G^2)$ on~\cite{Damour:2020tta,DiVecchia:2022owy}, and the flux at infinity depends on the asymptotic frame~\cite{Veneziano:2022zwh,Riva:2023xxm}. The mechanical loss of the two bodies is known at $\mathcal O(G^3)$~\cite{Manohar:2022dea,DiVecchia:2022piu} and, without spin, at $\mathcal O(G^4)$~\cite{Georgoudis:2026jlo,Bohnenblust:2026mal} (see also Ref.~\cite{Heissenberg:2025ocy}). With spin the dissipative sector lags behind the conservative one: the energy loss at $\mathcal O(G^4)$ is known through linear order~\cite{Jakobsen:2023hig}, the angular-momentum loss only through $\mathcal O(G^3)$~\cite{Jakobsen:2023hig,Heissenberg:2023uvo,Zhu:ZenodoKerr,PRL1}, and the quadratic-spin losses at $\mathcal O(G^4)$ only in the PN expansion~\cite{Bini:2026spin2}. Two gaps thus remain at $\mathcal O(G^4)$: the angular-momentum loss with spin, and the quadratic-spin energy loss at all velocities.

In this Letter we close both gaps. We compute the fourth-order losses for aligned spins through quadratic order, with general spin-induced quadrupoles, using worldline quantum field theory (WQFT). The angular-momentum loss is the harder of the two: beyond the impulses it requires the change of the impact parameter~\cite{Jakobsen:2026ayw,Bohnenblust:2026mal}, which raises propagator powers and brings in radiative cuts absent from the angle, while spin raises the numerator ranks. The integral reduction grows nearly tenfold from the spinless problem, to over half a million three-loop integrals. Both losses nevertheless reduce to closed forms in six logarithmic and dilogarithmic functions (\EM{C}), and the spin-induced quadrupole dominates their leading self-spin coefficients. For black holes the spin per unit mass is $a_i=Gm_i\chi_i$ with $|\chi_i|\le1$, so at fixed $\chi_i$ a term of formal order $G^nS^k$ is of physical order $n+k$. For aligned Kerr black holes the new $G^4S$ term thus completes, with the known $G^2S^3$~\cite{Alessio:2022rr,Alessio:2025flu} and $G^3S^2$~\cite{Zhu:ZenodoKerr,PRL1} terms, the spin-dependent nonabsorptive angular-momentum loss at physical fifth order; the quadratic-spin terms are part of physical sixth order.

\begin{figure}[t]
\centering
\resizebox{\columnwidth}{!}{\begin{tikzpicture}[
  font=\footnotesize,
  bodyone/.style={draw=blue!55!black,line width=.95pt},
  bodytwo/.style={draw=black!77,line width=.95pt},
  guide/.style={draw=black!47,line width=.45pt,densely dashed},
  measure/.style={<->,>=Stealth,draw=black!77,line width=.55pt},
  motion/.style={-{Stealth[length=4pt,width=3.5pt]}},
  label on white/.style={fill=white,inner sep=1.5pt}]
\draw[guide] (-4.13,.68)--(1.70,.68);
\draw[guide] (.47,.59)--(3.63,1.66);
\draw[measure] (-4.02,-.68)--node[midway,left,inner sep=2pt] {$b_{\rm in}$} (-4.02,.68);
\draw[measure] (3.67,.82)--node[midway,right,inner sep=2pt] {$b_{\rm out}$} (3.41,1.59);
\draw[bodyone] (-4.13,-.68)--(-2.20,-.68)
  .. controls (-.80,-.68) and (-.32,-.54) .. (1.51,.083)
  --(3.97,.92);
\draw[bodytwo] (4.13,.68)--(2.20,.68)
  .. controls (.80,.68) and (.32,.54) .. (-1.51,-.083)
  --(-3.97,-.92);
\draw[bodyone,motion] (-3.36,-.68)--(-2.55,-.68);
\draw[bodytwo,motion] (3.36,.68)--(2.55,.68);
\draw[bodyone,motion] (3.26,.68)--(3.97,.92);
\draw[bodytwo,motion] (-3.26,-.68)--(-3.97,-.92);
\draw[bodyone] (-3.55,1.52)--(-3.00,1.52);
\node[anchor=west,text=blue!55!black] at (-2.95,1.52) {body 1, spin $\odot$};
\draw[bodytwo] (-3.55,1.17)--(-3.00,1.17);
\node[anchor=west,text=black!77] at (-2.95,1.17) {body 2, spin $\otimes$};
\draw[draw=red!62!black,line width=.75pt,-{Stealth[length=3.5pt]},
  decorate,decoration={snake,amplitude=.85pt,segment length=4.2pt},
  preaction={draw=white,line width=2.2pt}]
  (.08,.11)--(.77,1.37);
\node[anchor=west,label on white,text=red!62!black] at (.82,1.29) {radiation};
\end{tikzpicture}}
\caption{Scattering in the incoming center-of-mass frame. The impact parameters $b_{\rm in}$ and $b_{\rm out}$ are the perpendicular separations of the incoming and outgoing asymptotes. The spins are normal to the orbital plane ($\odot$, $\otimes$), here antiparallel to each other for illustration. The wavy arrow represents the radiation.}
\label{fig:geometry}
\end{figure}
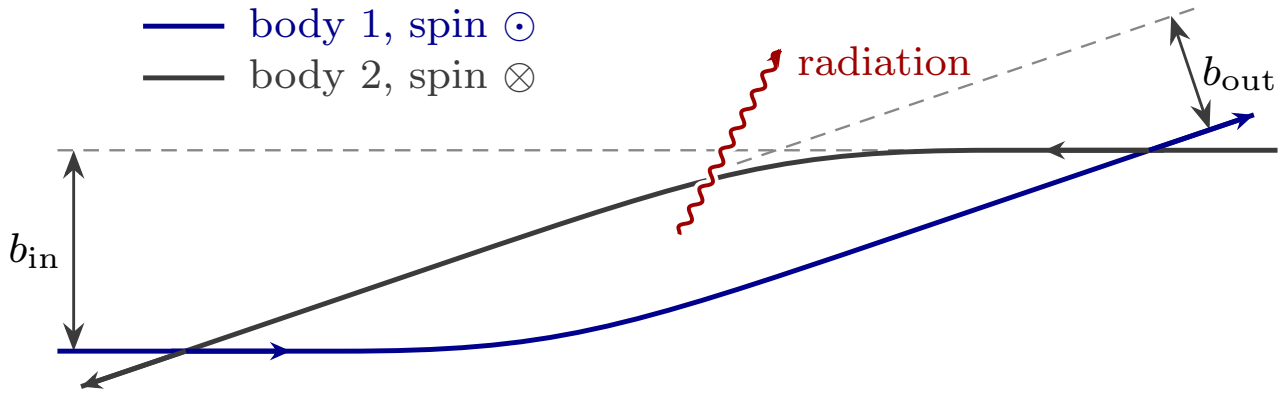

\section{Scattering problem}
Two compact bodies of masses $m_i$ scatter with incoming relative speed $v$ and impact parameter $b$, the separation perpendicular to both incoming velocities (Fig.~\ref{fig:geometry}). Each spin is parallel or antiparallel to the orbital angular momentum, with signed spin per unit mass $a_i$. We neglect absorption, keep both spin magnitudes fixed, and retain terms through quadratic order in spin. Each body has the gauge-fixed $\mathcal N=2$ worldline action~\cite{Jakobsen:2021lvp,Jakobsen:2021zvh},
\begin{align}
\mathcal A_i&=-m_i\!\int\!d\tau\Big[\tfrac12g_{\mu\nu}\dot x_i^\mu\dot x_i^\nu+i\bar\psi_{i,a}D_\tau\psi_i^a\nonumber\\
&\mathrel{+}\tfrac12R_{abcd}\bar\psi_i^a\psi_i^b\bar\psi_i^c\psi_i^d+\CE{i}E_{ab}P_{cd}\bar\psi_i^a\psi_i^b\bar\psi_i^c\psi_i^d\Big].
\label{eq:action}
\end{align}
Here $\tau$ is proper time and $\psi_i^a$ are complex Grassmann vectors in a local Lorentz frame, whose bilinear $S_i^{ab}=-i(\bar\psi_i^a\psi_i^b-\bar\psi_i^b\psi_i^a)$ is the spin tensor per unit mass. The derivative $D_\tau$ contains the spin connection, $E_{ab}=R_{a\mu b\nu}\dot x_i^\mu\dot x_i^\nu$ is the tidal field of the companion, and $P_{ab}$ projects onto the rest space of the body~\cite{Jakobsen:2022fcj}. The first term moves the mass monopole and the second transports the spin. The third couples the spin-induced quadrupole of a Kerr black hole to the tidal field, and the fourth changes that quadrupole at fixed mass and spin. In units of the Kerr value the quadrupole is $C_{ES^2,i}=1-\CE{i}$~\cite{Levi:2015msa}: $\CE{i}=0$ for Kerr, while for a neutron star the coefficient depends on the equation of state~\cite{Laarakkers:1997hb,Pappas:2012ns}.

We use $c=1$ and the mostly-minus metric, with relative Lorentz factor $\sigma=u_1\cdot u_2=(1-v^2)^{-1/2}$ and $k=\sigma v$. In the incoming center-of-mass frame the total energy is $E=\sqrt{m_1^2+m_2^2+2m_1m_2\sigma}$, body $i$ has energy $E_i=(m_i^2+m_1m_2\sigma)/E$, and the momentum is $\pinf=m_1m_2k/E$. The orbital angular momentum is $L=b\pinf$ and the total is $J=L+a_1E_1+a_2E_2$. We write $M=m_1+m_2$ and $\hat a_i=a_i/b$.

We compute the energy $E_{\rm rad}$ and the total angular momentum $J_{\rm rad}$ lost by the two bodies, incoming minus outgoing values. This mechanical loss, orbital plus spin, contains both the radiated and the zero-frequency contributions. We evaluate it in the incoming center-of-mass frame about the incoming center of energy, where the boost charge $J^{0i}$, including its spin part, vanishes; this fixes the frame and the origin. At fixed $a_i$,
\begin{equation}
\begin{aligned}
E_{\rm rad}&=G^3\Erad{3}+G^4\Erad{4}+\mathcal O(G^5),\\
J_{\rm rad}&=G^2\Jrad{2}+G^3\Jrad{3}+G^4\Jrad{4}+\mathcal O(G^5),
\end{aligned}
\label{eq:loss-expansion}
\end{equation}
where the $G^2$ term is purely zero-frequency~\cite{Damour:2020tta}. We compute $\Erad{4}$ and $\Jrad{4}$ from the asymptotic trajectories. The impulses along the incoming velocities give $\Erad{4}$. The change of the impact parameter, together with the impulses, gives the dynamical loss of $EL=bm_1m_2k$, and the zero-frequency part follows separately from the asymptotic momenta. With $(EL)_{\rm loss}=(EL)_{\rm in}-(EL)_{\rm out}$,
\begin{equation}
\Jrad{4}=\frac{(EL)^{(4)}_{\rm loss}}{E}+\Big(a_1+a_2-\frac{J}{E}\Big)\Erad{4}.
\label{eq:Jconv}
\end{equation}
Here $E$ and $J$ are incoming values and products are truncated at total spin degree two. The second term converts the loss of $EL$ into that of $J$; it follows from $EE_i=m_i^2+p_1\cdot p_2$ and neglects $E_{\rm rad}J_{\rm rad}=\mathcal O(G^5)$ and $P_{\rm rad}^2=\mathcal O(G^6)$. Both coefficients are quadratic polynomials in $\hat a_i$ with the eight spin structures of the angle calculation~\cite{PRL1}: $1$, $\hat a_1$, $\hat a_2$, $\hat a_1^2$, $\hat a_1\hat a_2$, $\hat a_2^2$, $\CE{1}\hat a_1^2$ and $\CE{2}\hat a_2^2$.

The conservative fourth-order angle contains eight further structures, which couple spin to two powers of the tidal curvature~\cite{PRL1,Kim:2021rfj} and are nonzero for Kerr black holes~\cite{Bautista:2026iji}. They do not enter the fourth-order losses: each carries a factor $G^2$ and two curvatures~\cite{PRL1}, so at $G^4$ it acts only through the linearized field of the companion, conservatively. It changes the deflection but reaches the losses only from $G^5$. With black-hole scaling of their coefficients, spin-independent tides enter at higher order still~\cite{Cheung:2020sdj,Jakobsen:2023pvx}. Horizon absorption changes the mass and spin angular momentum of a Kerr black hole from physical sixth order, at formal $G^5S$ and $G^3S^3$~\cite{Bautista:2026iji,Saketh:2023bul}.

\section{Computation}
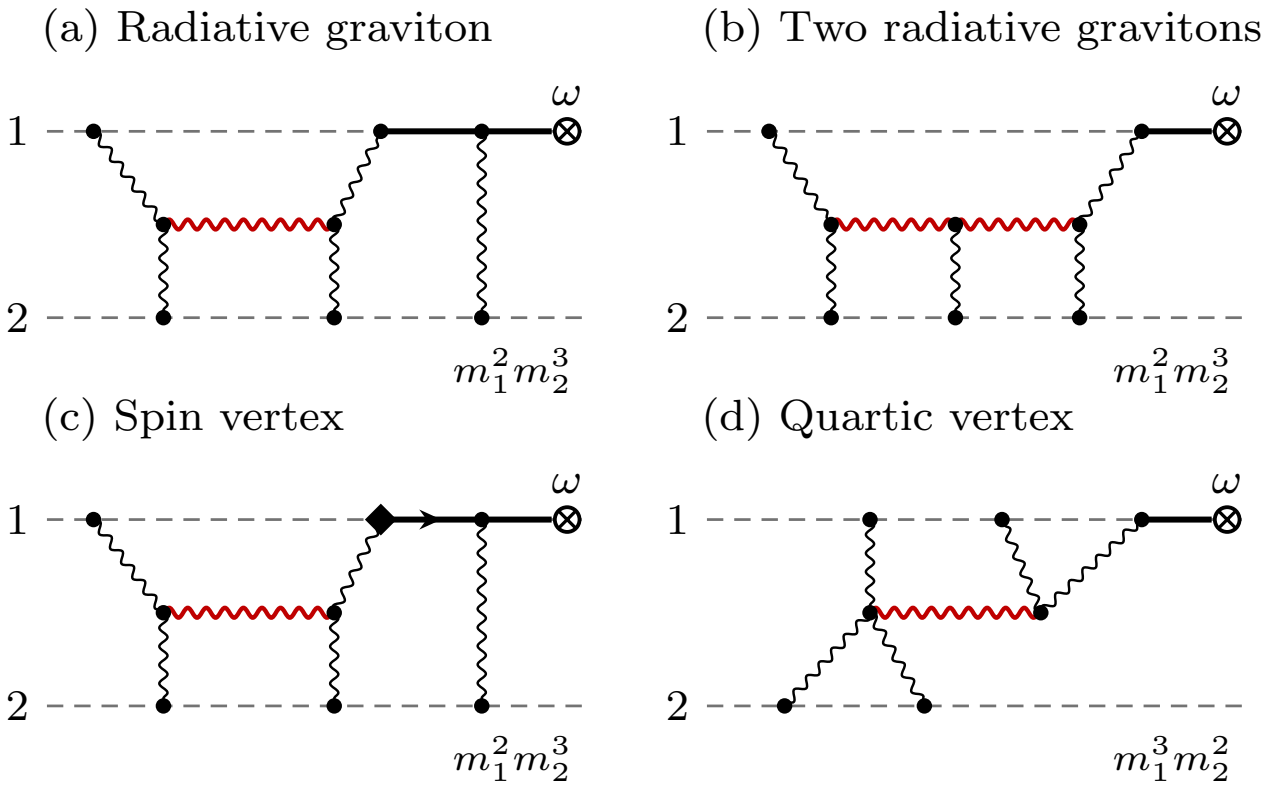
\begin{figure}[t]
\centering
\resizebox{\columnwidth}{!}{\begin{tikzpicture}[
  font=\fontsize{8}{9}\selectfont,
  bg/.style={densely dashed,line width=.5pt,black!55},
  zl/.style={line width=1.1pt},
  psl/.style={line width=1.1pt,postaction={decorate},decoration={markings,
    mark=at position .6 with {\arrow{Stealth[length=4pt,width=3.6pt]}}}},
  gr/.style={line width=.45pt,decorate,decoration={snake,amplitude=.75pt,segment length=3.4pt}},
  rad/.style={line width=.8pt,red!75!black,decorate,decoration={snake,amplitude=.9pt,segment length=3.4pt}},
  v/.style={circle,fill=black,inner sep=1.0pt},
  bulk/.style={circle,fill=black,inner sep=1.0pt},
  sv/.style={diamond,fill=black,inner sep=1.5pt},
  cut/.style={line width=1.1pt,-{Stealth[length=4.5pt,width=4pt]}},
  obs/.style={draw,circle,fill=white,line width=.7pt,inner sep=1.6pt,path picture={\draw[line width=.6pt] (path picture bounding box.north west)--(path picture bounding box.south east) (path picture bounding box.south west)--(path picture bounding box.north east);}}]
\begin{scope}
  \node[anchor=west] at (-.45,1.25) {(a) Radiative graviton};
  \node[anchor=north east,font=\fontsize{7.5}{8}\selectfont] at (3.2,-.68) {$m_1^2m_2^3$};
  \draw[bg] (-.3,.6)--(3.2,.6); \draw[bg] (-.3,-.6)--(3.2,-.6);
  \node[left] at (-.3,.6) {$1$}; \node[left] at (-.3,-.6) {$2$};
  \coordinate (A) at (.45,0); \coordinate (B) at (1.55,0);
  \draw[gr] (0,.6)--(A); \draw[gr] (A)--(.45,-.6);
  \draw[rad] (A)--(B);
  \draw[gr] (B)--(1.55,-.6); \draw[gr] (B)--(1.85,.6);
  \draw[zl] (1.85,.6)--(2.5,.6);
  \draw[gr] (2.5,.6)--(2.5,-.6);
  \foreach \p in {(0,.6),(.45,-.6),(1.55,-.6),(1.85,.6),(2.5,.6),(2.5,-.6)} \node[v] at \p{};
  \node[bulk] at (A){}; \node[bulk] at (B){};
  \draw[zl] (2.5,.6)--(2.95,.6); \node[obs] at (3.05,.6){}; \node[above=1.5pt] at (3.05,.6){$\omega$};
\end{scope}
\begin{scope}[xshift=4.25cm]
  \node[anchor=west] at (-.45,1.25) {(b) Two radiative gravitons};
  \node[anchor=north east,font=\fontsize{7.5}{8}\selectfont] at (3.2,-.68) {$m_1^2m_2^3$};
  \draw[bg] (-.3,.6)--(3.2,.6); \draw[bg] (-.3,-.6)--(3.2,-.6);
  \node[left] at (-.3,.6) {$1$}; \node[left] at (-.3,-.6) {$2$};
  \coordinate (A) at (.5,0); \coordinate (B) at (1.3,0); \coordinate (C) at (2.1,0);
  \draw[gr] (.1,.6)--(A); \draw[gr] (A)--(.5,-.6);
  \draw[rad] (A)--(B); \draw[gr] (B)--(1.3,-.6);
  \draw[rad] (B)--(C);
  \draw[gr] (C)--(2.5,.6); \draw[gr] (C)--(2.1,-.6);
  \foreach \p in {(.1,.6),(.5,-.6),(1.3,-.6),(2.5,.6),(2.1,-.6)} \node[v] at \p{};
  \node[bulk] at (A){}; \node[bulk] at (B){}; \node[bulk] at (C){};
  \draw[zl] (2.5,.6)--(2.95,.6); \node[obs] at (3.05,.6){}; \node[above=1.5pt] at (3.05,.6){$\omega$};
\end{scope}
\begin{scope}[yshift=-2.5cm]
  \node[anchor=west] at (-.45,1.25) {(c) Spin vertex};
  \node[anchor=north east,font=\fontsize{7.5}{8}\selectfont] at (3.2,-.68) {$m_1^2m_2^3$};
  \draw[bg] (-.3,.6)--(3.2,.6); \draw[bg] (-.3,-.6)--(3.2,-.6);
  \node[left] at (-.3,.6) {$1$}; \node[left] at (-.3,-.6) {$2$};
  \coordinate (A) at (.45,0); \coordinate (B) at (1.55,0);
  \draw[gr] (0,.6)--(A); \draw[gr] (A)--(.45,-.6);
  \draw[rad] (A)--(B);
  \draw[gr] (B)--(1.55,-.6); \draw[gr] (B)--(1.85,.6);
  \draw[psl] (1.85,.6)--(2.5,.6);
  \draw[gr] (2.5,.6)--(2.5,-.6);
  \foreach \p in {(0,.6),(.45,-.6),(1.55,-.6),(2.5,.6),(2.5,-.6)} \node[v] at \p{};
  \node[sv] at (1.85,.6){};
  \node[bulk] at (A){}; \node[bulk] at (B){};
  \draw[zl] (2.5,.6)--(2.95,.6); \node[obs] at (3.05,.6){}; \node[above=1.5pt] at (3.05,.6){$\omega$};
\end{scope}
\begin{scope}[xshift=4.25cm,yshift=-2.5cm]
  \node[anchor=west] at (-.45,1.25) {(d) Quartic vertex};
  \node[anchor=north east,font=\fontsize{7.5}{8}\selectfont] at (3.2,-.68) {$m_1^3m_2^2$};
  \draw[bg] (-.3,.6)--(3.2,.6); \draw[bg] (-.3,-.6)--(3.2,-.6);
  \node[left] at (-.3,.6) {$1$}; \node[left] at (-.3,-.6) {$2$};
  \coordinate (W) at (.75,0); \coordinate (B) at (1.85,0);
  \draw[gr] (.75,.6)--(W); \draw[gr] (W)--(.2,-.6); \draw[gr] (W)--(1.1,-.6);
  \draw[rad] (W)--(B);
  \draw[gr] (B)--(1.6,.6); \draw[gr] (B)--(2.5,.6);
  \foreach \p in {(.75,.6),(.2,-.6),(1.1,-.6),(1.6,.6),(2.5,.6)} \node[v] at \p{};
  \node[bulk] at (W){}; \node[bulk] at (B){};
  \draw[zl] (2.5,.6)--(2.95,.6); \node[obs] at (3.05,.6){}; \node[above=1.5pt] at (3.05,.6){$\omega$};
\end{scope}
\end{tikzpicture}}
\caption{Representative $G^4$ worldline diagrams, labeled by their mass dependence. Dashed lines are the unperturbed trajectories and wavy lines gravitons; red gravitons can go on shell and supply the radiative cuts. Solid segments carry the response of a body from one vertex to the next, in position (plain) or spin (arrow). The crossed circle is the outgoing line of body~1, of frequency $\omega$. (a),(b) One and two radiative gravitons. (c) A spin vertex (diamond) and the spin response. (d) A four-graviton vertex.}
\label{fig:diagrams}
\end{figure}

We compute the asymptotic trajectories in WQFT~\cite{Mogull:2020sak} with retarded propagators~\cite{Jakobsen:2022psy,Jakobsen:2022fcj} and the vertices and conventions of Ref.~\cite{PRL1}. Let $F_i^\mu(\omega)$ be the Fourier transform of the force along the worldline of body $i$, with $\omega$ conjugate to proper time (crossed circle in Fig.~\ref{fig:diagrams}). Its value at $\omega=0$ is the impulse. Its slope weights the force by the time at which it acts and so gives the shift of the outgoing asymptote, $\Delta b_i^\mu=iF_i^{\mu\prime}(0)/m_i$~\cite{Jakobsen:2026ayw,Bohnenblust:2026mal}; the change of the impact parameter follows from $\Delta b_2^\mu-\Delta b_1^\mu$.

This derivative is the new element relative to the angle. We keep $\omega$ until the vertices and propagators are expanded, and the derivative then raises propagator powers. In 128 three-loop graphs every choice of loop momenta leaves a radiative propagator dependent on $\omega$, so both its principal-value and on-shell parts are differentiated. Regions with one or two radiative gravitons (R and RR) give the dynamical loss. In R the fourth-order shift has a $1/\epsilon$ pole in $d=4-2\epsilon$. It cancels in every spin structure against the product of the first-order shift, itself infrared divergent, and the third-order dissipative impulse. The $\mathcal O(\epsilon)$ part of that impulse then leaves a finite term that the pole cancellation does not test.

The static loss comes from gravitons of vanishing energy, whose emission depends only on the incoming and outgoing momenta~\cite{DiVecchia:2022owy,Alessio:2022rr,Georgoudis:2026jlo,Bohnenblust:2026mal}; we insert the spinning impulses through $G^3$~\cite{Jakobsen:2022fcj,PRL1}. The radiation itself sources a further permanent change of the field, the nonlinear memory. Its contribution to the angular-momentum loss vanishes without spin~\cite{Bohnenblust:2026mal} and, we find, through quadratic order in aligned spins: reflecting the two momentum components transverse to the incoming direction leaves the radiated energy density unchanged but reverses its angular-momentum weight.

Integrating over the interaction times puts each straight worldline on shell, $\int d\tau\,e^{i\tau u\cdot\ell}=2\pi\delta(u\cdot\ell)$, and leaves three-loop integrals with linear worldline propagators $1/(u\cdot\ell)$ and graviton propagators. The on-shell part of a retarded graviton propagator, its radiative cut, is proportional to $\mathrm{sgn}(\ell^0)\delta(\ell^2)$, so positive and negative energies enter with opposite signs~\cite{PRL1}. The integrals fall into five cut families of the two two-body topologies of the angle; the probe sectors do not radiate. In every integral required through quadratic spin, the powers of the three linear propagators beyond the base cuts have an odd sum. This selects the parity sector whose master integrals are polylogarithms~\cite{Bohnenblust:2026mal}; the elliptic integrals of the conservative angle~\cite{PRL1,Bern:2021dqo,Dlapa:2021vgp} belong to the other sector and do not appear. One single-graviton-cut family, absent from the angle, holds 98 of the 136 masters. We obtain the new masters from differential equations in $x=\sigma-k\in(0,1)$~\cite{Kotikov:1990kg,Henn:2013pwa}, with boundary constants from direct region integrals at the static point~\cite{Beneke:1997zp}, none taken from a known result. The integrands are generated with FORM~\cite{Vermaseren:2000nd,Ruijl:2017dtg} and reduced by integration by parts~\cite{Chetyrkin:1981qh,Laporta:2000dsw} with Kira~\cite{Klappert:2020nbg,Lange:2025fba} and FireFly~\cite{Klappert:2019emp,Klappert:2020aqs}, keeping the energy-sign weights of the cuts.

\begin{table}[t]
\caption{Size of the integration-by-parts reduction, cumulative in spin. Rank: largest total power of numerator factors. Equations: generated and, of these, linearly independent, summed over the systems with recorded counts (133, 428 and 962; lower bounds). Last two rows: the largest single system, in its check representation.}
\label{tab:growth}
\begin{tabular*}{\columnwidth}{@{\extracolsep{\fill}}lrrr@{}}
\toprule
 & Spinless & Through $S^1$ & Through $S^2$\\
\midrule
Distinct integrals & 54\,853 & 178\,107 & 519\,047\\
Highest numerator rank & 8 & 9 & 10\\
\addlinespace[2pt]
Linear systems & 142 & 437 & 1\,000\\
Equations ($10^{9}$) & 10.9 & 33.4 & 111.1\\
Independent ($10^{9}$) & 3.4 & 10.9 & 34.4\\
\addlinespace[2pt]
Largest system ($10^{9}$) & 0.89 & 1.61 & 2.85\\
Its peak memory (TB) & 0.42 & 0.68 & 1.62\\
\bottomrule
\end{tabular*}
\end{table}

The reduction dominates the cost (Table~\ref{tab:growth}): through quadratic spin it involves about ten times as many integrals and equations as the spinless problem. Numerator ranks reach ten, and the raised denominator powers sum to as much as six. Memory, not the number of integrals, is the bottleneck: the largest system serves only 205 integrals, yet it generates $2.85\times10^{9}$ equations and needs 1.62~TB. We therefore split the reduction by family, denominator powers and seed range into 1000 systems that share the same masters. Reversing a cut energy changes its sign weight, so the corresponding symmetry relations cannot be used. Two equivalent representations cross-check every reduction through linear spin and, at quadratic spin, the hardest case of each family and power level (62 pairs). The recorded runs took about $2.7\times10^{4}$ core hours. The 136 masters do not grow with spin; the cost lies in reducing the higher-rank integrals.

We reconstruct closed forms from series expansions. For each spin structure, region and observable, $E\,\Erad{4}$ and the dynamical part of $(EL)^{(4)}_{\rm loss}$ contain only the mass monomials $m_1^2m_2^4$, $m_1^3m_2^3$ and $m_1^4m_2^2$, so the first two orders in the mass ratio and body exchange fix them. This leaves 96 functions $\mathcal Q(\sigma)$: eight spin structures, three monomials, two observables and two regions (\EM{C}). The differential equations give each as an exact series in $w=(1-x)/(1+x)$, through $w^{1000}$ in R, which we match to
\begin{equation}
\mathcal Q=k^p\sum_{i=1}^{6}r_i(\sigma)\,F_i(\sigma),
\label{eq:ansatz}
\end{equation}
with an integer $p$, rational functions $r_i$ with denominators $\sigma^n(\sigma-1)^m(\sigma+1)^{m'}$, where $n\le11$ and $m,m'\le5$, and, with the rapidity $h=-\log x$, the six functions
\begin{equation}
\begin{aligned}
F_1&=1,\qquad F_2=\frac hk,\qquad F_3=h^2,\\
F_4&=\frac{\Li(w)-\Li(-w)}{2k},\\
F_5&=\frac{\Li(-x)-\Li(-1/x)-h\log[2(1+\sigma)]}{k},\\
F_6&=\frac{\tfrac12\big[\Li(-x^2)-\Li(-1/x^2)\big]-2h\log(2\sigma)}{k}.
\end{aligned}
\label{eq:basis}
\end{equation}
They are singular only at $x=0,\pm1,\pm i$, of which only the ultrarelativistic and static limits, $x=0$ and $x=1$, are physical. At quadratic spin each R function needs 92--109 rational coefficients, fixed by linear algebra, and then reproduces a further 356--373 series coefficients not used in the fit. The reconstruction is unique within the ansatz and agrees with the direct numerical evaluation of the master integrals at four velocities and three mass ratios. Region RR needs only $F_{1,2,3}$, and quadratic spin needs no function beyond those of the lower spin orders.

\section{Results and discussion}
Both losses follow from Eq.~\eqref{eq:closed} (\EM{C}), whose functions are listed in the ancillary files (\texttt{anc}); the static terms involve only $h$ and $h^2$. Without spin both losses agree with the two published calculations~\cite{Georgoudis:2026jlo,Bohnenblust:2026mal} at equal and unequal masses, which tests the whole chain from the trajectories to Eq.~\eqref{eq:Jconv}, including the static part and the origin. The energy loss agrees with the published result through linear spin~\cite{Jakobsen:2023hig}. The low-velocity expansions agree exactly, for general masses, with the 26 available PN terms~\cite{Bini:2023spin,Bini:2026spin2}, six of them quadratic in spin at the Kerr quadrupole value. The leading velocity terms of all eight spin structures agree with Eq.~\eqref{eq:lowv}, which we derive separately from PN fluxes along the scattering hyperbola (\EM{A}); this is the only independent test of the non-Kerr quadrupole terms.

These checks have limits. RR is suppressed by at least $v^3$ relative to R in every compared coefficient, so the PN comparisons test R only, and they reach neither the tail nor the next-to-leading spin-orbit order. At arbitrary velocity the external checks cover the spinless losses and the energy through linear spin. The spin-dependent $J_{\rm rad}$ and the quadratic-spin $E_{\rm rad}$ are tested externally only at low velocity, and otherwise by internal checks: infrared-pole cancellation, the mass structure, and the agreement of the closed forms with the numerical master integrals.
\begin{figure}[t]
\includegraphics[width=\columnwidth]{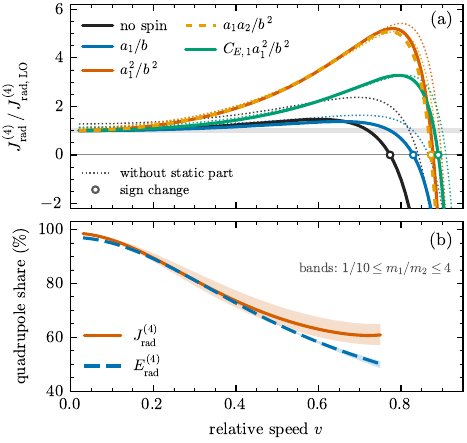}
\caption{(a) Coefficients of $G^4$ in $J_{\rm rad}$ at equal masses for five spin structures, each divided by its leading low-velocity term in Eq.~\eqref{eq:lowv}, denoted LO, versus the relative speed $v$. The two Kerr quadratic structures nearly coincide. Dotted: without the static part; gray band: $\pm10\%$; circles: sign changes. (b) Share of each Kerr self-spin coefficient due to the spin-induced quadrupole at equal masses; bands: $1/10\le m_1/m_2\le4$.}
\label{fig:jrad}
\end{figure}

Figure~\ref{fig:jrad}(a) shows what only an all-velocity result provides. Each coefficient is divided by its leading term as $v\to0$; at equal masses body exchange leaves five distinct coefficients. The angular-momentum coefficients depart from their PN limits by 10\% near $v=0.3$ without spin and at linear order, and already between $v=0.14$ and $0.21$ at quadratic order [see also Fig.~\ref{fig:illus}(c)]. All five change sign at high velocity, whereas the energy coefficients [Fig.~\ref{fig:illus}(a)] keep their sign up to $v=0.99$. These are signs of individual coefficients, not of the total losses. The static part enters at leading order, where it is $-3/11$ of the spinless loss, and lowers the velocities of the sign changes.

The losses depend on the internal structure of the bodies through the quadrupole. In Eq.~\eqref{eq:lowv} the coefficient of $a_i^2$ in $\Jrad{4}$ is proportional to $6+462\,C_{ES^2,i}$, where only the second term is due to the spin-induced quadrupole. For Kerr the quadrupole thus supplies $462/468\simeq99\%$ of this self-spin term as $v\to0$. At equal masses its share falls to 81\% at $v=0.3$ and 63\% at $v=0.6$ [79--84\% and 60--68\% for $1/10\le m_1/m_2\le4$; Fig.~\ref{fig:jrad}(b)]. For the energy, $30+998\,C_{ES^2,i}$ gives a Kerr share of $97\%$ as $v\to0$.

The losses also fix part of the deflection at the next order. Expanding Eq.~\eqref{eq:linresp} to $G^5$ gives Eq.~\eqref{eq:lin5}, which combines the conservative angle through $G^3$ with the losses through $G^4$. The \texttt{anc} files give this term at first order in the mass ratio through quadratic spin. Each insertion of radiation reaction costs one power of the mass ratio, so terms nonlinear in the losses first enter at second order. Without spin our result agrees at 14 velocities with the linear-response part of the first-self-force angle~\cite{Driesse:2024feo}, as isolated in Ref.~\cite{Georgoudis:2026jlo}. One order lower the same expansion reproduces the linear-spin dissipative angle of Ref.~\cite{Jakobsen:2023hig}.

\begin{table}[t]
\caption{New $G^4S^2$ terms as a fraction of the accumulated losses through formal $G^4$ and quadratic spin, in units of $10^{-4}$, at equal masses. BBH: Kerr black holes with $\chi_1=\chi_2=0.7$. NS: $\chi_1=0.4$ and $C_{ES^2,1}=8$, with a nonspinning companion.}
\label{tab:pheno}
\begin{tabular*}{\columnwidth}{@{\extracolsep{\fill}}lc S[table-format=2.2] S[table-format=2.2] S[table-format=2.2] S[table-format=1.2]@{}}
\toprule
 & & \multicolumn{2}{c}{BBH} & \multicolumn{2}{c}{NS}\\
\cmidrule(lr){3-4}\cmidrule(l){5-6}
$v$ & $b/(GM)$ & {$E_{\rm rad}$} & {$J_{\rm rad}$} & {$E_{\rm rad}$} & {$J_{\rm rad}$}\\
\midrule
0.5 & 20 & 44.3 & 16.9 & 19.7 & 7.69\\
    & 40 & 7.02 & 1.47 & 3.21 & 0.68\\
    & 80 & 1.02 & 0.11 & 0.47 & 0.05\\
\addlinespace[2pt]
0.7 & 20 & 40.6 & 6.29 & 15.1 & 2.65\\
    & 40 & 5.83 & 0.44 & 2.24 & 0.19\\
    & 80 & 0.79 & 0.03 & 0.31 & 0.01\\
\bottomrule
\end{tabular*}
\end{table}

\section{Phenomenology}
How much does spin change the losses in a flyby? Take two equal-mass Kerr black holes with $|\chi_i|=0.7$ at $b=20\,GM$ and $v=0.5$. Relative to the spinless encounter, spins aligned with the orbital angular momentum lower $\Erad{4}$ by 8.8\% and $\Jrad{4}$ by 10.5\%; antialigned spins raise them by 10.5\% and 12.7\% [Fig.~\ref{fig:illus}(b)].

Table~\ref{tab:pheno} isolates the new $G^4S^2$ terms as a fraction of each accumulated loss, $G^3$ and $G^4$ for the energy and $G^2$ through $G^4$ for the angular momentum, all through quadratic spin in the same conventions~\cite{Alessio:2022rr,Riva:2022fru,Jakobsen:2023hig,PRL1}. For the aligned example above they amount to $0.44\%$ of the energy and $0.17\%$ of the angular momentum, and they decrease with $b$. The PM series itself converges slowly at the closest encounter: at $v=0.5$ and $b/(GM)=20$, $40$, $80$ the spinless fourth-to-third-order ratios are $0.92$, $0.46$, $0.23$ for the energy and $0.40$, $0.20$, $0.10$ for the angular momentum, so the entries at $b=20\,GM$ indicate magnitudes only. At fixed $\chi_i$ the $G^4S^2$ terms are one contribution at physical sixth order.

A neutron star has a larger spin-induced quadrupole than a black hole of the same mass and spin: fits at $1.4$ solar masses give $C_{ES^2}=2.0$--$7.4$, depending on the equation of state~\cite{Laarakkers:1997hb,Pappas:2012ns}. For the illustrative $C_{ES^2,1}=8$ of Table~\ref{tab:pheno}, changing only the quadrupole from its Kerr value multiplies the $a_1^2$ term of $\Jrad{4}$ by 7.7 at $v=0.1$ and by 5.4 at $v=0.6$.

For a light nonspinning body passing a Kerr black hole with $|\chi_2|=0.7$ at $v=0.5$ and $b=20\,Gm_2$, Eq.~\eqref{eq:lin5} gives a fifth-order correction per unit mass ratio of $0.071^\circ$ for aligned and $0.106^\circ$ for antialigned spin, against $0.086^\circ$ without spin [Fig.~\ref{fig:illus}(d)]. Strong-field comparisons with NR require resummation~\cite{Damour:2014afa,Rettegno:2023ghr,Buonanno:2024vkx}.

\section{Conclusions}
We have obtained the energy and mechanical angular-momentum losses of two nonabsorbing bodies at fourth PM order, for aligned spins through quadratic order and general spin-induced quadrupoles, in closed form at all velocities and mass ratios. The quadratic-spin energy loss and the linear- and quadratic-spin angular-momentum losses are new; the latter combine the dynamical change of the trajectories with the zero-frequency contribution. With them the dissipative sector reaches the formal PM and spin orders of the aligned-spin conservative angle. The spin-induced quadrupole supplies most of the self-spin losses at low velocity, so the radiation carries a direct imprint of the internal structure of the bodies, and finite-size coefficients must be treated consistently in the conservative and dissipative sectors. Our results provide the dissipative input for EOB models of scattering and, for aligned spins, of bound orbits~\cite{Buonanno:2024byg,Cho:2021arx,Nagar:2024dzj}, and they fix the fifth-order deflection linear in the losses at first self-force order. Open problems are an independent all-velocity check of the spin-dependent terms, generic spin orientations, for which the spins precess, higher orders in spin, the fifth-order losses, and the effect of these inputs on resummed waveform models for next-generation detectors.

\section*{Acknowledgments}
The work of S.M.H. is supported by the Academic Research Sabbatical Program (ARSP) of the University of Regensburg.
The authors gratefully acknowledge the computational and data resources provided by the Leibniz Supercomputing Centre (www.lrz.de) under project pn93no.

\section*{Data availability}
The functions of Eq.~\eqref{eq:closed} and the fifth-order angle linear in the losses are provided, with benchmark values and a usage example, as plain-text ancillary files (\texttt{anc}) with the arXiv version.

\section*{AI use disclosure}
AI tools (Claude Opus 5.5) were used to streamline the computational setup and to polish the manuscript. The authors checked all output and take full responsibility for the content.

\bibliography{refs}

\begin{thebibliography}{89}%
\makeatletter
\providecommand \@ifxundefined [1]{%
 \@ifx{#1\undefined}
}%
\providecommand \@ifnum [1]{%
 \ifnum #1\expandafter \@firstoftwo
 \else \expandafter \@secondoftwo
 \fi
}%
\providecommand \@ifx [1]{%
 \ifx #1\expandafter \@firstoftwo
 \else \expandafter \@secondoftwo
 \fi
}%
\providecommand \natexlab [1]{#1}%
\providecommand \enquote  [1]{``#1''}%
\providecommand \bibnamefont  [1]{#1}%
\providecommand \bibfnamefont [1]{#1}%
\providecommand \citenamefont [1]{#1}%
\providecommand \href@noop [0]{\@secondoftwo}%
\providecommand \href [0]{\begingroup \@sanitize@url \@href}%
\providecommand \@href[1]{\@@startlink{#1}\@@href}%
\providecommand \@@href[1]{\endgroup#1\@@endlink}%
\providecommand \@sanitize@url [0]{\catcode `\\12\catcode `\$12\catcode
  `\&12\catcode `\#12\catcode `\^12\catcode `\_12\catcode `\%12\relax}%
\providecommand \@@startlink[1]{}%
\providecommand \@@endlink[0]{}%
\providecommand \url  [0]{\begingroup\@sanitize@url \@url }%
\providecommand \@url [1]{\endgroup\@href {#1}{\urlprefix }}%
\providecommand \urlprefix  [0]{URL }%
\providecommand \Eprint [0]{\href }%
\providecommand \doibase [0]{https://doi.org/}%
\providecommand \selectlanguage [0]{\@gobble}%
\providecommand \bibinfo  [0]{\@secondoftwo}%
\providecommand \bibfield  [0]{\@secondoftwo}%
\providecommand \translation [1]{[#1]}%
\providecommand \BibitemOpen [0]{}%
\providecommand \bibitemStop [0]{}%
\providecommand \bibitemNoStop [0]{.\EOS\space}%
\providecommand \EOS [0]{\spacefactor3000\relax}%
\providecommand \BibitemShut  [1]{\csname bibitem#1\endcsname}%
\let\auto@bib@innerbib\@empty
\bibitem [{\citenamefont {Abbott}\ \emph {et~al.}(2016)\citenamefont {Abbott}
  \emph {et~al.}}]{LIGOScientific:2016aoc}%
  \BibitemOpen
  \bibfield  {author} {\bibinfo {author} {\bibfnamefont {B.~P.}\ \bibnamefont
  {Abbott}} \emph {et~al.} (\bibinfo {collaboration} {LIGO Scientific,
  Virgo}),\ }\bibfield  {title} {\bibinfo {title} {{Observation of
  Gravitational Waves from a Binary Black Hole Merger}},\ }\href
  {https://doi.org/10.1103/PhysRevLett.116.061102} {\bibfield  {journal}
  {\bibinfo  {journal} {Phys. Rev. Lett.}\ }\textbf {\bibinfo {volume} {116}},\
  \bibinfo {pages} {061102} (\bibinfo {year} {2016})},\ \Eprint
  {https://arxiv.org/abs/1602.03837} {arXiv:1602.03837 [gr-qc]} \BibitemShut
  {NoStop}%
\bibitem [{\citenamefont {{LIGO Scientific, Virgo, and KAGRA
  Collaborations}}(2026)}]{LIGOScientific:2026gwtc5}%
  \BibitemOpen
  \bibfield  {author} {\bibinfo {author} {\bibnamefont {{LIGO Scientific,
  Virgo, and KAGRA Collaborations}}},\ }\href@noop {} {\bibinfo {title}
  {{GWTC-5.0: Observations from the Second Part of the Fourth LIGO-Virgo-KAGRA
  Observing Run and Updates to the Gravitational-Wave Transient Catalog}}}
  (\bibinfo {year} {2026}),\ \Eprint {https://arxiv.org/abs/2605.27225}
  {arXiv:2605.27225 [gr-qc]} \BibitemShut {NoStop}%
\bibitem [{\citenamefont {Abac}\ \emph {et~al.}(2025)\citenamefont {Abac} \emph
  {et~al.}}]{LVK:GW250114}%
  \BibitemOpen
  \bibfield  {author} {\bibinfo {author} {\bibfnamefont {A.~G.}\ \bibnamefont
  {Abac}} \emph {et~al.} (\bibinfo {collaboration} {LIGO Scientific, Virgo,
  KAGRA}),\ }\bibfield  {title} {\bibinfo {title} {{GW250114: Testing Hawking's
  Area Law and the Kerr Nature of Black Holes}},\ }\href
  {https://doi.org/10.1103/kw5g-d732} {\bibfield  {journal} {\bibinfo
  {journal} {Phys. Rev. Lett.}\ }\textbf {\bibinfo {volume} {135}},\ \bibinfo
  {pages} {111403} (\bibinfo {year} {2025})},\ \Eprint
  {https://arxiv.org/abs/2509.08054} {arXiv:2509.08054 [gr-qc]} \BibitemShut
  {NoStop}%
\bibitem [{\citenamefont {Abac}\ \emph {et~al.}(2026)\citenamefont {Abac} \emph
  {et~al.}}]{ET:2025xjr}%
  \BibitemOpen
  \bibfield  {author} {\bibinfo {author} {\bibfnamefont {A.}~\bibnamefont
  {Abac}} \emph {et~al.} (\bibinfo {collaboration} {ET}),\ }\bibfield  {title}
  {\bibinfo {title} {{The Science of the Einstein Telescope}},\ }\href
  {https://doi.org/10.1088/1475-7516/2026/03/081} {\bibfield  {journal}
  {\bibinfo  {journal} {J. Cosmol. Astropart. Phys.}\ }\textbf {\bibinfo
  {volume} {03}}\bibfield  {number} {\bibinfo  {number} { (2026)},\ \bibinfo
  {pages} {081}},\ }\Eprint {https://arxiv.org/abs/2503.12263}
  {arXiv:2503.12263 [gr-qc]} \BibitemShut {NoStop}%
\bibitem [{\citenamefont {Evans}\ \emph {et~al.}(2021)\citenamefont {Evans}
  \emph {et~al.}}]{Evans:2021gyd}%
  \BibitemOpen
  \bibfield  {author} {\bibinfo {author} {\bibfnamefont {M.}~\bibnamefont
  {Evans}} \emph {et~al.},\ }\href@noop {} {\bibinfo {title} {{A Horizon Study
  for Cosmic Explorer: Science, Observatories, and Community}}} (\bibinfo
  {year} {2021}),\ \Eprint {https://arxiv.org/abs/2109.09882} {arXiv:2109.09882
  [astro-ph.IM]} \BibitemShut {NoStop}%
\bibitem [{\citenamefont {Amaro-Seoane}\ \emph {et~al.}(2017)\citenamefont
  {Amaro-Seoane} \emph {et~al.}}]{LISA:2017pwj}%
  \BibitemOpen
  \bibfield  {author} {\bibinfo {author} {\bibfnamefont {P.}~\bibnamefont
  {Amaro-Seoane}} \emph {et~al.} (\bibinfo {collaboration} {LISA}),\
  }\href@noop {} {\bibinfo {title} {{Laser Interferometer Space Antenna}}}
  (\bibinfo {year} {2017}),\ \Eprint {https://arxiv.org/abs/1702.00786}
  {arXiv:1702.00786 [astro-ph.IM]} \BibitemShut {NoStop}%
\bibitem [{\citenamefont {P\"urrer}\ and\ \citenamefont
  {Haster}(2020)}]{Purrer:2019jcp}%
  \BibitemOpen
  \bibfield  {author} {\bibinfo {author} {\bibfnamefont {M.}~\bibnamefont
  {P\"urrer}}\ and\ \bibinfo {author} {\bibfnamefont {C.-J.}\ \bibnamefont
  {Haster}},\ }\bibfield  {title} {\bibinfo {title} {{Gravitational waveform
  accuracy requirements for future ground-based detectors}},\ }\href
  {https://doi.org/10.1103/PhysRevResearch.2.023151} {\bibfield  {journal}
  {\bibinfo  {journal} {Phys. Rev. Res.}\ }\textbf {\bibinfo {volume} {2}},\
  \bibinfo {pages} {023151} (\bibinfo {year} {2020})},\ \Eprint
  {https://arxiv.org/abs/1912.10055} {arXiv:1912.10055 [gr-qc]} \BibitemShut
  {NoStop}%
\bibitem [{\citenamefont {Afshordi}\ \emph {et~al.}(2025)\citenamefont
  {Afshordi} \emph {et~al.}}]{LISAWaveformWG:2023}%
  \BibitemOpen
  \bibfield  {author} {\bibinfo {author} {\bibfnamefont {N.}~\bibnamefont
  {Afshordi}} \emph {et~al.} (\bibinfo {collaboration} {LISA Consortium
  Waveform Working Group}),\ }\bibfield  {title} {\bibinfo {title} {{Waveform
  Modelling for the Laser Interferometer Space Antenna}},\ }\href
  {https://doi.org/10.1007/s41114-025-00056-1} {\bibfield  {journal} {\bibinfo
  {journal} {Living Rev. Relativ.}\ }\textbf {\bibinfo {volume} {28}},\
  \bibinfo {pages} {9} (\bibinfo {year} {2025})},\ \Eprint
  {https://arxiv.org/abs/2311.01300} {arXiv:2311.01300 [gr-qc]} \BibitemShut
  {NoStop}%
\bibitem [{\citenamefont {Dhani}\ \emph {et~al.}(2025)\citenamefont {Dhani},
  \citenamefont {V{\"o}lkel}, \citenamefont {Buonanno}, \citenamefont
  {Estelles}, \citenamefont {Gair}, \citenamefont {Pfeiffer}, \citenamefont
  {Pompili},\ and\ \citenamefont {Toubiana}}]{Dhani:2024jja}%
  \BibitemOpen
  \bibfield  {author} {\bibinfo {author} {\bibfnamefont {A.}~\bibnamefont
  {Dhani}}, \bibinfo {author} {\bibfnamefont {S.~H.}\ \bibnamefont
  {V{\"o}lkel}}, \bibinfo {author} {\bibfnamefont {A.}~\bibnamefont
  {Buonanno}}, \bibinfo {author} {\bibfnamefont {H.}~\bibnamefont {Estelles}},
  \bibinfo {author} {\bibfnamefont {J.}~\bibnamefont {Gair}}, \bibinfo {author}
  {\bibfnamefont {H.~P.}\ \bibnamefont {Pfeiffer}}, \bibinfo {author}
  {\bibfnamefont {L.}~\bibnamefont {Pompili}},\ and\ \bibinfo {author}
  {\bibfnamefont {A.}~\bibnamefont {Toubiana}},\ }\bibfield  {title} {\bibinfo
  {title} {{Systematic Biases in Estimating the Properties of Black Holes Due
  to Inaccurate Gravitational-Wave Models}},\ }\href
  {https://doi.org/10.1103/5pks-qz6b} {\bibfield  {journal} {\bibinfo
  {journal} {Phys. Rev. X}\ }\textbf {\bibinfo {volume} {15}},\ \bibinfo
  {pages} {031036} (\bibinfo {year} {2025})},\ \Eprint
  {https://arxiv.org/abs/2404.05811} {arXiv:2404.05811 [gr-qc]} \BibitemShut
  {NoStop}%
\bibitem [{\citenamefont {Poisson}(1998)}]{Poisson:1997ha}%
  \BibitemOpen
  \bibfield  {author} {\bibinfo {author} {\bibfnamefont {E.}~\bibnamefont
  {Poisson}},\ }\bibfield  {title} {\bibinfo {title} {{Gravitational waves from
  inspiraling compact binaries: The quadrupole-moment term}},\ }\href
  {https://doi.org/10.1103/PhysRevD.57.5287} {\bibfield  {journal} {\bibinfo
  {journal} {Phys. Rev. D}\ }\textbf {\bibinfo {volume} {57}},\ \bibinfo
  {pages} {5287} (\bibinfo {year} {1998})},\ \Eprint
  {https://arxiv.org/abs/gr-qc/9709032} {arXiv:gr-qc/9709032} \BibitemShut
  {NoStop}%
\bibitem [{\citenamefont {Krishnendu}\ \emph {et~al.}(2017)\citenamefont
  {Krishnendu}, \citenamefont {Arun},\ and\ \citenamefont
  {Mishra}}]{Krishnendu:2017shb}%
  \BibitemOpen
  \bibfield  {author} {\bibinfo {author} {\bibfnamefont {N.~V.}\ \bibnamefont
  {Krishnendu}}, \bibinfo {author} {\bibfnamefont {K.~G.}\ \bibnamefont
  {Arun}},\ and\ \bibinfo {author} {\bibfnamefont {C.~K.}\ \bibnamefont
  {Mishra}},\ }\bibfield  {title} {\bibinfo {title} {{Testing the binary black
  hole nature of a compact binary coalescence}},\ }\href
  {https://doi.org/10.1103/PhysRevLett.119.091101} {\bibfield  {journal}
  {\bibinfo  {journal} {Phys. Rev. Lett.}\ }\textbf {\bibinfo {volume} {119}},\
  \bibinfo {pages} {091101} (\bibinfo {year} {2017})},\ \Eprint
  {https://arxiv.org/abs/1701.06318} {arXiv:1701.06318 [gr-qc]} \BibitemShut
  {NoStop}%
\bibitem [{\citenamefont {Abbott}\ \emph {et~al.}(2025)\citenamefont {Abbott}
  \emph {et~al.}}]{LIGOScientific:2021sio}%
  \BibitemOpen
  \bibfield  {author} {\bibinfo {author} {\bibfnamefont {R.}~\bibnamefont
  {Abbott}} \emph {et~al.} (\bibinfo {collaboration} {LIGO Scientific, VIRGO,
  KAGRA}),\ }\bibfield  {title} {\bibinfo {title} {{Tests of General Relativity
  with GWTC-3}},\ }\href {https://doi.org/10.1103/PhysRevD.112.084080}
  {\bibfield  {journal} {\bibinfo  {journal} {Phys. Rev. D}\ }\textbf {\bibinfo
  {volume} {112}},\ \bibinfo {pages} {084080} (\bibinfo {year} {2025})},\
  \Eprint {https://arxiv.org/abs/2112.06861} {arXiv:2112.06861 [gr-qc]}
  \BibitemShut {NoStop}%
\bibitem [{\citenamefont {Blanchet}(2024)}]{Blanchet:2013haa}%
  \BibitemOpen
  \bibfield  {author} {\bibinfo {author} {\bibfnamefont {L.}~\bibnamefont
  {Blanchet}},\ }\bibfield  {title} {\bibinfo {title} {{Post-Newtonian theory
  for gravitational waves}},\ }\href
  {https://doi.org/10.1007/s41114-024-00050-z} {\bibfield  {journal} {\bibinfo
  {journal} {Living Rev. Relativ.}\ }\textbf {\bibinfo {volume} {27}},\
  \bibinfo {pages} {4} (\bibinfo {year} {2024})},\ \Eprint
  {https://arxiv.org/abs/1310.1528} {arXiv:1310.1528 [gr-qc]} \BibitemShut
  {NoStop}%
\bibitem [{\citenamefont {Levi}(2020)}]{Levi:2018nxp}%
  \BibitemOpen
  \bibfield  {author} {\bibinfo {author} {\bibfnamefont {M.}~\bibnamefont
  {Levi}},\ }\bibfield  {title} {\bibinfo {title} {{Effective Field Theories of
  Post-Newtonian Gravity: A comprehensive review}},\ }\href
  {https://doi.org/10.1088/1361-6633/ab12bc} {\bibfield  {journal} {\bibinfo
  {journal} {Rep. Prog. Phys.}\ }\textbf {\bibinfo {volume} {83}},\ \bibinfo
  {pages} {075901} (\bibinfo {year} {2020})},\ \Eprint
  {https://arxiv.org/abs/1807.01699} {arXiv:1807.01699 [hep-th]} \BibitemShut
  {NoStop}%
\bibitem [{\citenamefont {Barack}\ and\ \citenamefont
  {Pound}(2019)}]{Barack:2018yvs}%
  \BibitemOpen
  \bibfield  {author} {\bibinfo {author} {\bibfnamefont {L.}~\bibnamefont
  {Barack}}\ and\ \bibinfo {author} {\bibfnamefont {A.}~\bibnamefont {Pound}},\
  }\bibfield  {title} {\bibinfo {title} {{Self-force and radiation reaction in
  general relativity}},\ }\href {https://doi.org/10.1088/1361-6633/aae552}
  {\bibfield  {journal} {\bibinfo  {journal} {Rep. Prog. Phys.}\ }\textbf
  {\bibinfo {volume} {82}},\ \bibinfo {pages} {016904} (\bibinfo {year}
  {2019})},\ \Eprint {https://arxiv.org/abs/1805.10385} {arXiv:1805.10385
  [gr-qc]} \BibitemShut {NoStop}%
\bibitem [{\citenamefont {Pretorius}(2005)}]{Pretorius:2005gq}%
  \BibitemOpen
  \bibfield  {author} {\bibinfo {author} {\bibfnamefont {F.}~\bibnamefont
  {Pretorius}},\ }\bibfield  {title} {\bibinfo {title} {{Evolution of binary
  black hole spacetimes}},\ }\href
  {https://doi.org/10.1103/PhysRevLett.95.121101} {\bibfield  {journal}
  {\bibinfo  {journal} {Phys. Rev. Lett.}\ }\textbf {\bibinfo {volume} {95}},\
  \bibinfo {pages} {121101} (\bibinfo {year} {2005})},\ \Eprint
  {https://arxiv.org/abs/gr-qc/0507014} {arXiv:gr-qc/0507014} \BibitemShut
  {NoStop}%
\bibitem [{\citenamefont {Buonanno}\ and\ \citenamefont
  {Damour}(1999)}]{Buonanno:1998gg}%
  \BibitemOpen
  \bibfield  {author} {\bibinfo {author} {\bibfnamefont {A.}~\bibnamefont
  {Buonanno}}\ and\ \bibinfo {author} {\bibfnamefont {T.}~\bibnamefont
  {Damour}},\ }\bibfield  {title} {\bibinfo {title} {{Effective one-body
  approach to general relativistic two-body dynamics}},\ }\href
  {https://doi.org/10.1103/PhysRevD.59.084006} {\bibfield  {journal} {\bibinfo
  {journal} {Phys. Rev. D}\ }\textbf {\bibinfo {volume} {59}},\ \bibinfo
  {pages} {084006} (\bibinfo {year} {1999})},\ \Eprint
  {https://arxiv.org/abs/gr-qc/9811091} {arXiv:gr-qc/9811091} \BibitemShut
  {NoStop}%
\bibitem [{\citenamefont {Westpfahl}(1985)}]{Westpfahl:1985tsl}%
  \BibitemOpen
  \bibfield  {author} {\bibinfo {author} {\bibfnamefont {K.}~\bibnamefont
  {Westpfahl}},\ }\bibfield  {title} {\bibinfo {title} {{High-Speed Scattering
  of Charged and Uncharged Particles in General Relativity}},\ }\href@noop {}
  {\bibfield  {journal} {\bibinfo  {journal} {Fortschr. Phys.}\ }\textbf
  {\bibinfo {volume} {33}},\ \bibinfo {pages} {417} (\bibinfo {year}
  {1985})}\BibitemShut {NoStop}%
\bibitem [{\citenamefont {Damour}(2016)}]{Damour:2016gwp}%
  \BibitemOpen
  \bibfield  {author} {\bibinfo {author} {\bibfnamefont {T.}~\bibnamefont
  {Damour}},\ }\bibfield  {title} {\bibinfo {title} {{Gravitational scattering,
  post-Minkowskian approximation and Effective One-Body theory}},\ }\href
  {https://doi.org/10.1103/PhysRevD.94.104015} {\bibfield  {journal} {\bibinfo
  {journal} {Phys. Rev. D}\ }\textbf {\bibinfo {volume} {94}},\ \bibinfo
  {pages} {104015} (\bibinfo {year} {2016})},\ \Eprint
  {https://arxiv.org/abs/1609.00354} {arXiv:1609.00354 [gr-qc]} \BibitemShut
  {NoStop}%
\bibitem [{\citenamefont {Cheung}\ \emph {et~al.}(2018)\citenamefont {Cheung},
  \citenamefont {Rothstein},\ and\ \citenamefont {Solon}}]{Cheung:2018wkq}%
  \BibitemOpen
  \bibfield  {author} {\bibinfo {author} {\bibfnamefont {C.}~\bibnamefont
  {Cheung}}, \bibinfo {author} {\bibfnamefont {I.~Z.}\ \bibnamefont
  {Rothstein}},\ and\ \bibinfo {author} {\bibfnamefont {M.~P.}\ \bibnamefont
  {Solon}},\ }\bibfield  {title} {\bibinfo {title} {{From Scattering Amplitudes
  to Classical Potentials in the Post-Minkowskian Expansion}},\ }\href
  {https://doi.org/10.1103/PhysRevLett.121.251101} {\bibfield  {journal}
  {\bibinfo  {journal} {Phys. Rev. Lett.}\ }\textbf {\bibinfo {volume} {121}},\
  \bibinfo {pages} {251101} (\bibinfo {year} {2018})},\ \Eprint
  {https://arxiv.org/abs/1808.02489} {arXiv:1808.02489 [hep-th]} \BibitemShut
  {NoStop}%
\bibitem [{\citenamefont {Kosower}\ \emph {et~al.}(2019)\citenamefont
  {Kosower}, \citenamefont {Maybee},\ and\ \citenamefont
  {O'Connell}}]{Kosower:2018adc}%
  \BibitemOpen
  \bibfield  {author} {\bibinfo {author} {\bibfnamefont {D.~A.}\ \bibnamefont
  {Kosower}}, \bibinfo {author} {\bibfnamefont {B.}~\bibnamefont {Maybee}},\
  and\ \bibinfo {author} {\bibfnamefont {D.}~\bibnamefont {O'Connell}},\
  }\bibfield  {title} {\bibinfo {title} {{Amplitudes, Observables, and
  Classical Scattering}},\ }\href {https://doi.org/10.1007/JHEP02(2019)137}
  {\bibfield  {journal} {\bibinfo  {journal} {J. High Energy Phys.}\ }\textbf
  {\bibinfo {volume} {02}}\bibfield  {number} {\bibinfo  {number} { (2019)},\
  \bibinfo {pages} {137}},\ }\Eprint {https://arxiv.org/abs/1811.10950}
  {arXiv:1811.10950 [hep-th]} \BibitemShut {NoStop}%
\bibitem [{\citenamefont {Bern}\ \emph {et~al.}(2019)\citenamefont {Bern},
  \citenamefont {Cheung}, \citenamefont {Roiban}, \citenamefont {Shen},
  \citenamefont {Solon},\ and\ \citenamefont {Zeng}}]{Bern:2019nnu}%
  \BibitemOpen
  \bibfield  {author} {\bibinfo {author} {\bibfnamefont {Z.}~\bibnamefont
  {Bern}}, \bibinfo {author} {\bibfnamefont {C.}~\bibnamefont {Cheung}},
  \bibinfo {author} {\bibfnamefont {R.}~\bibnamefont {Roiban}}, \bibinfo
  {author} {\bibfnamefont {C.-H.}\ \bibnamefont {Shen}}, \bibinfo {author}
  {\bibfnamefont {M.~P.}\ \bibnamefont {Solon}},\ and\ \bibinfo {author}
  {\bibfnamefont {M.}~\bibnamefont {Zeng}},\ }\bibfield  {title} {\bibinfo
  {title} {{Scattering Amplitudes and the Conservative Hamiltonian for Binary
  Systems at Third Post-Minkowskian Order}},\ }\href
  {https://doi.org/10.1103/PhysRevLett.122.201603} {\bibfield  {journal}
  {\bibinfo  {journal} {Phys. Rev. Lett.}\ }\textbf {\bibinfo {volume} {122}},\
  \bibinfo {pages} {201603} (\bibinfo {year} {2019})},\ \Eprint
  {https://arxiv.org/abs/1901.04424} {arXiv:1901.04424 [hep-th]} \BibitemShut
  {NoStop}%
\bibitem [{\citenamefont {K\"alin}\ and\ \citenamefont
  {Porto}(2020)}]{Kalin:2020mvi}%
  \BibitemOpen
  \bibfield  {author} {\bibinfo {author} {\bibfnamefont {G.}~\bibnamefont
  {K\"alin}}\ and\ \bibinfo {author} {\bibfnamefont {R.~A.}\ \bibnamefont
  {Porto}},\ }\bibfield  {title} {\bibinfo {title} {{Post-Minkowskian Effective
  Field Theory for Conservative Binary Dynamics}},\ }\href
  {https://doi.org/10.1007/JHEP11(2020)106} {\bibfield  {journal} {\bibinfo
  {journal} {J. High Energy Phys.}\ }\textbf {\bibinfo {volume} {11}}\bibfield
  {number} {\bibinfo  {number} { (2020)},\ \bibinfo {pages} {106}},\ }\Eprint
  {https://arxiv.org/abs/2006.01184} {arXiv:2006.01184 [hep-th]} \BibitemShut
  {NoStop}%
\bibitem [{\citenamefont {Mogull}\ \emph {et~al.}(2021)\citenamefont {Mogull},
  \citenamefont {Plefka},\ and\ \citenamefont {Steinhoff}}]{Mogull:2020sak}%
  \BibitemOpen
  \bibfield  {author} {\bibinfo {author} {\bibfnamefont {G.}~\bibnamefont
  {Mogull}}, \bibinfo {author} {\bibfnamefont {J.}~\bibnamefont {Plefka}},\
  and\ \bibinfo {author} {\bibfnamefont {J.}~\bibnamefont {Steinhoff}},\
  }\bibfield  {title} {\bibinfo {title} {{Classical black hole scattering from
  a worldline quantum field theory}},\ }\href
  {https://doi.org/10.1007/JHEP02(2021)048} {\bibfield  {journal} {\bibinfo
  {journal} {J. High Energy Phys.}\ }\textbf {\bibinfo {volume} {02}}\bibfield
  {number} {\bibinfo  {number} { (2021)},\ \bibinfo {pages} {048}},\ }\Eprint
  {https://arxiv.org/abs/2010.02865} {arXiv:2010.02865 [hep-th]} \BibitemShut
  {NoStop}%
\bibitem [{\citenamefont {Di~Vecchia}\ \emph {et~al.}(2024)\citenamefont
  {Di~Vecchia}, \citenamefont {Heissenberg}, \citenamefont {Russo},\ and\
  \citenamefont {Veneziano}}]{DiVecchia:2023frv}%
  \BibitemOpen
  \bibfield  {author} {\bibinfo {author} {\bibfnamefont {P.}~\bibnamefont
  {Di~Vecchia}}, \bibinfo {author} {\bibfnamefont {C.}~\bibnamefont
  {Heissenberg}}, \bibinfo {author} {\bibfnamefont {R.}~\bibnamefont {Russo}},\
  and\ \bibinfo {author} {\bibfnamefont {G.}~\bibnamefont {Veneziano}},\
  }\bibfield  {title} {\bibinfo {title} {{The gravitational eikonal: from
  particle, string and brane collisions to black-hole encounters}},\ }\href
  {https://doi.org/10.1016/j.physrep.2024.06.002} {\bibfield  {journal}
  {\bibinfo  {journal} {Phys. Rep.}\ }\textbf {\bibinfo {volume} {1083}},\
  \bibinfo {pages} {1} (\bibinfo {year} {2024})},\ \Eprint
  {https://arxiv.org/abs/2306.16488} {arXiv:2306.16488 [hep-th]} \BibitemShut
  {NoStop}%
\bibitem [{\citenamefont {Buonanno}\ \emph
  {et~al.}(2024{\natexlab{a}})\citenamefont {Buonanno}, \citenamefont {Mogull},
  \citenamefont {Patil},\ and\ \citenamefont {Pompili}}]{Buonanno:2024byg}%
  \BibitemOpen
  \bibfield  {author} {\bibinfo {author} {\bibfnamefont {A.}~\bibnamefont
  {Buonanno}}, \bibinfo {author} {\bibfnamefont {G.}~\bibnamefont {Mogull}},
  \bibinfo {author} {\bibfnamefont {R.}~\bibnamefont {Patil}},\ and\ \bibinfo
  {author} {\bibfnamefont {L.}~\bibnamefont {Pompili}},\ }\bibfield  {title}
  {\bibinfo {title} {{Post-Minkowskian Theory Meets the Spinning
  Effective-One-Body Approach for Bound-Orbit Waveforms}},\ }\href
  {https://doi.org/10.1103/PhysRevLett.133.211402} {\bibfield  {journal}
  {\bibinfo  {journal} {Phys. Rev. Lett.}\ }\textbf {\bibinfo {volume} {133}},\
  \bibinfo {pages} {211402} (\bibinfo {year} {2024}{\natexlab{a}})},\ \Eprint
  {https://arxiv.org/abs/2405.19181} {arXiv:2405.19181 [gr-qc]} \BibitemShut
  {NoStop}%
\bibitem [{\citenamefont {Damour}\ and\ \citenamefont
  {Rettegno}(2023)}]{Damour:2022ybd}%
  \BibitemOpen
  \bibfield  {author} {\bibinfo {author} {\bibfnamefont {T.}~\bibnamefont
  {Damour}}\ and\ \bibinfo {author} {\bibfnamefont {P.}~\bibnamefont
  {Rettegno}},\ }\bibfield  {title} {\bibinfo {title} {{Strong-field scattering
  of two black holes: Numerical relativity meets post-Minkowskian gravity}},\
  }\href {https://doi.org/10.1103/PhysRevD.107.064051} {\bibfield  {journal}
  {\bibinfo  {journal} {Phys. Rev. D}\ }\textbf {\bibinfo {volume} {107}},\
  \bibinfo {pages} {064051} (\bibinfo {year} {2023})},\ \Eprint
  {https://arxiv.org/abs/2211.01399} {arXiv:2211.01399 [gr-qc]} \BibitemShut
  {NoStop}%
\bibitem [{\citenamefont {Rettegno}\ \emph {et~al.}(2023)\citenamefont
  {Rettegno}, \citenamefont {Pratten}, \citenamefont {Thomas}, \citenamefont
  {Schmidt},\ and\ \citenamefont {Damour}}]{Rettegno:2023ghr}%
  \BibitemOpen
  \bibfield  {author} {\bibinfo {author} {\bibfnamefont {P.}~\bibnamefont
  {Rettegno}}, \bibinfo {author} {\bibfnamefont {G.}~\bibnamefont {Pratten}},
  \bibinfo {author} {\bibfnamefont {L.~M.}\ \bibnamefont {Thomas}}, \bibinfo
  {author} {\bibfnamefont {P.}~\bibnamefont {Schmidt}},\ and\ \bibinfo {author}
  {\bibfnamefont {T.}~\bibnamefont {Damour}},\ }\bibfield  {title} {\bibinfo
  {title} {{Strong-field scattering of two spinning black holes: Numerical
  relativity versus post-Minkowskian gravity}},\ }\href
  {https://doi.org/10.1103/PhysRevD.108.124016} {\bibfield  {journal} {\bibinfo
   {journal} {Phys. Rev. D}\ }\textbf {\bibinfo {volume} {108}},\ \bibinfo
  {pages} {124016} (\bibinfo {year} {2023})},\ \Eprint
  {https://arxiv.org/abs/2307.06999} {arXiv:2307.06999 [gr-qc]} \BibitemShut
  {NoStop}%
\bibitem [{\citenamefont {Long}\ \emph {et~al.}(2025)\citenamefont {Long},
  \citenamefont {Pfeiffer}, \citenamefont {Buonanno}, \citenamefont {Jakobsen},
  \citenamefont {Mogull}, \citenamefont {Ramos-Buades}, \citenamefont
  {R{\"u}ter}, \citenamefont {Kidder},\ and\ \citenamefont
  {Scheel}}]{Long:2025nmj}%
  \BibitemOpen
  \bibfield  {author} {\bibinfo {author} {\bibfnamefont {O.}~\bibnamefont
  {Long}}, \bibinfo {author} {\bibfnamefont {H.~P.}\ \bibnamefont {Pfeiffer}},
  \bibinfo {author} {\bibfnamefont {A.}~\bibnamefont {Buonanno}}, \bibinfo
  {author} {\bibfnamefont {G.~U.}\ \bibnamefont {Jakobsen}}, \bibinfo {author}
  {\bibfnamefont {G.}~\bibnamefont {Mogull}}, \bibinfo {author} {\bibfnamefont
  {A.}~\bibnamefont {Ramos-Buades}}, \bibinfo {author} {\bibfnamefont {H.~R.}\
  \bibnamefont {R{\"u}ter}}, \bibinfo {author} {\bibfnamefont {L.~E.}\
  \bibnamefont {Kidder}},\ and\ \bibinfo {author} {\bibfnamefont {M.~A.}\
  \bibnamefont {Scheel}},\ }\bibfield  {title} {\bibinfo {title} {{Highly
  accurate simulations of asymmetric black-hole scattering and cross validation
  of effective-one-body models}},\ }\href {https://doi.org/10.1103/p6fx-7798}
  {\bibfield  {journal} {\bibinfo  {journal} {Phys. Rev. D}\ }\textbf {\bibinfo
  {volume} {112}},\ \bibinfo {pages} {124039} (\bibinfo {year} {2025})},\
  \Eprint {https://arxiv.org/abs/2507.08071} {arXiv:2507.08071 [gr-qc]}
  \BibitemShut {NoStop}%
\bibitem [{\citenamefont {Nagar}\ \emph {et~al.}(2024)\citenamefont {Nagar},
  \citenamefont {Gamba}, \citenamefont {Rettegno}, \citenamefont {Fantini},\
  and\ \citenamefont {Bernuzzi}}]{Nagar:2024dzj}%
  \BibitemOpen
  \bibfield  {author} {\bibinfo {author} {\bibfnamefont {A.}~\bibnamefont
  {Nagar}}, \bibinfo {author} {\bibfnamefont {R.}~\bibnamefont {Gamba}},
  \bibinfo {author} {\bibfnamefont {P.}~\bibnamefont {Rettegno}}, \bibinfo
  {author} {\bibfnamefont {V.}~\bibnamefont {Fantini}},\ and\ \bibinfo {author}
  {\bibfnamefont {S.}~\bibnamefont {Bernuzzi}},\ }\bibfield  {title} {\bibinfo
  {title} {{Effective-one-body waveform model for noncircularized, planar,
  coalescing black hole binaries: The importance of radiation reaction}},\
  }\href {https://doi.org/10.1103/PhysRevD.110.084001} {\bibfield  {journal}
  {\bibinfo  {journal} {Phys. Rev. D}\ }\textbf {\bibinfo {volume} {110}},\
  \bibinfo {pages} {084001} (\bibinfo {year} {2024})},\ \Eprint
  {https://arxiv.org/abs/2404.05288} {arXiv:2404.05288 [gr-qc]} \BibitemShut
  {NoStop}%
\bibitem [{\citenamefont {Cho}\ \emph {et~al.}(2022)\citenamefont {Cho},
  \citenamefont {K{\"a}lin},\ and\ \citenamefont {Porto}}]{Cho:2021arx}%
  \BibitemOpen
  \bibfield  {author} {\bibinfo {author} {\bibfnamefont {G.}~\bibnamefont
  {Cho}}, \bibinfo {author} {\bibfnamefont {G.}~\bibnamefont {K{\"a}lin}},\
  and\ \bibinfo {author} {\bibfnamefont {R.~A.}\ \bibnamefont {Porto}},\
  }\bibfield  {title} {\bibinfo {title} {{From boundary data to bound states.
  Part III. Radiative effects}},\ }\href
  {https://doi.org/10.1007/JHEP04(2022)154} {\bibfield  {journal} {\bibinfo
  {journal} {J. High Energy Phys.}\ }\textbf {\bibinfo {volume} {04}}\bibfield
  {number} {\bibinfo  {number} { (2022)},\ \bibinfo {pages} {154}},\ }\bibinfo
  {note} {[Erratum: J. High Energy Phys. 07, 002 (2022)]},\ \Eprint
  {https://arxiv.org/abs/2112.03976} {arXiv:2112.03976 [hep-th]} \BibitemShut
  {NoStop}%
\bibitem [{\citenamefont {Bini}\ and\ \citenamefont
  {Damour}(2012)}]{Bini:2012ji}%
  \BibitemOpen
  \bibfield  {author} {\bibinfo {author} {\bibfnamefont {D.}~\bibnamefont
  {Bini}}\ and\ \bibinfo {author} {\bibfnamefont {T.}~\bibnamefont {Damour}},\
  }\bibfield  {title} {\bibinfo {title} {{Gravitational radiation reaction
  along general orbits in the effective one-body formalism}},\ }\href
  {https://doi.org/10.1103/PhysRevD.86.124012} {\bibfield  {journal} {\bibinfo
  {journal} {Phys. Rev. D}\ }\textbf {\bibinfo {volume} {86}},\ \bibinfo
  {pages} {124012} (\bibinfo {year} {2012})},\ \Eprint
  {https://arxiv.org/abs/1210.2834} {arXiv:1210.2834 [gr-qc]} \BibitemShut
  {NoStop}%
\bibitem [{\citenamefont {Damour}(2020)}]{Damour:2020tta}%
  \BibitemOpen
  \bibfield  {author} {\bibinfo {author} {\bibfnamefont {T.}~\bibnamefont
  {Damour}},\ }\bibfield  {title} {\bibinfo {title} {{Radiative contribution to
  classical gravitational scattering at the third order in $G$}},\ }\href
  {https://doi.org/10.1103/PhysRevD.102.124008} {\bibfield  {journal} {\bibinfo
   {journal} {Phys. Rev. D}\ }\textbf {\bibinfo {volume} {102}},\ \bibinfo
  {pages} {124008} (\bibinfo {year} {2020})},\ \Eprint
  {https://arxiv.org/abs/2010.01641} {arXiv:2010.01641 [gr-qc]} \BibitemShut
  {NoStop}%
\bibitem [{\citenamefont {Manohar}\ \emph {et~al.}(2022)\citenamefont
  {Manohar}, \citenamefont {Ridgway},\ and\ \citenamefont
  {Shen}}]{Manohar:2022dea}%
  \BibitemOpen
  \bibfield  {author} {\bibinfo {author} {\bibfnamefont {A.~V.}\ \bibnamefont
  {Manohar}}, \bibinfo {author} {\bibfnamefont {A.~K.}\ \bibnamefont
  {Ridgway}},\ and\ \bibinfo {author} {\bibfnamefont {C.-H.}\ \bibnamefont
  {Shen}},\ }\bibfield  {title} {\bibinfo {title} {{Radiated Angular Momentum
  and Dissipative Effects in Classical Scattering}},\ }\href
  {https://doi.org/10.1103/PhysRevLett.129.121601} {\bibfield  {journal}
  {\bibinfo  {journal} {Phys. Rev. Lett.}\ }\textbf {\bibinfo {volume} {129}},\
  \bibinfo {pages} {121601} (\bibinfo {year} {2022})},\ \Eprint
  {https://arxiv.org/abs/2203.04283} {arXiv:2203.04283 [hep-th]} \BibitemShut
  {NoStop}%
\bibitem [{\citenamefont {Jakobsen}\ and\ \citenamefont
  {Mogull}(2023)}]{Jakobsen:2022zsx}%
  \BibitemOpen
  \bibfield  {author} {\bibinfo {author} {\bibfnamefont {G.~U.}\ \bibnamefont
  {Jakobsen}}\ and\ \bibinfo {author} {\bibfnamefont {G.}~\bibnamefont
  {Mogull}},\ }\bibfield  {title} {\bibinfo {title} {{Linear response,
  Hamiltonian, and radiative spinning two-body dynamics}},\ }\href
  {https://doi.org/10.1103/PhysRevD.107.044033} {\bibfield  {journal} {\bibinfo
   {journal} {Phys. Rev. D}\ }\textbf {\bibinfo {volume} {107}},\ \bibinfo
  {pages} {044033} (\bibinfo {year} {2023})},\ \Eprint
  {https://arxiv.org/abs/2210.06451} {arXiv:2210.06451 [hep-th]} \BibitemShut
  {NoStop}%
\bibitem [{\citenamefont {Jakobsen}\ \emph
  {et~al.}(2023{\natexlab{a}})\citenamefont {Jakobsen}, \citenamefont {Mogull},
  \citenamefont {Plefka},\ and\ \citenamefont {Sauer}}]{Jakobsen:2023hig}%
  \BibitemOpen
  \bibfield  {author} {\bibinfo {author} {\bibfnamefont {G.~U.}\ \bibnamefont
  {Jakobsen}}, \bibinfo {author} {\bibfnamefont {G.}~\bibnamefont {Mogull}},
  \bibinfo {author} {\bibfnamefont {J.}~\bibnamefont {Plefka}},\ and\ \bibinfo
  {author} {\bibfnamefont {B.}~\bibnamefont {Sauer}},\ }\bibfield  {title}
  {\bibinfo {title} {{Dissipative Scattering of Spinning Black Holes at Fourth
  Post-Minkowskian Order}},\ }\href
  {https://doi.org/10.1103/PhysRevLett.131.241402} {\bibfield  {journal}
  {\bibinfo  {journal} {Phys. Rev. Lett.}\ }\textbf {\bibinfo {volume} {131}},\
  \bibinfo {pages} {241402} (\bibinfo {year} {2023}{\natexlab{a}})},\ \Eprint
  {https://arxiv.org/abs/2308.11514} {arXiv:2308.11514 [hep-th]} \BibitemShut
  {NoStop}%
\bibitem [{\citenamefont {Ahmed}\ and\ \citenamefont {Hasan}(2026)}]{PRL1}%
  \BibitemOpen
  \bibfield  {author} {\bibinfo {author} {\bibfnamefont {T.}~\bibnamefont
  {Ahmed}}\ and\ \bibinfo {author} {\bibfnamefont {S.~M.}\ \bibnamefont
  {Hasan}},\ }\href@noop {} {\bibinfo {title} {{Quadratic-in-spin scattering of
  compact bodies at fourth post-Minkowskian order}}} (\bibinfo {year} {2026}),\
  \Eprint {https://arxiv.org/abs/2611.29670} {arXiv:2611.29670 [hep-th]}
  \BibitemShut {NoStop}%
\bibitem [{\citenamefont {Bern}\ \emph {et~al.}(2021)\citenamefont {Bern},
  \citenamefont {Parra-Martinez}, \citenamefont {Roiban}, \citenamefont {Ruf},
  \citenamefont {Shen}, \citenamefont {Solon},\ and\ \citenamefont
  {Zeng}}]{Bern:2021dqo}%
  \BibitemOpen
  \bibfield  {author} {\bibinfo {author} {\bibfnamefont {Z.}~\bibnamefont
  {Bern}}, \bibinfo {author} {\bibfnamefont {J.}~\bibnamefont
  {Parra-Martinez}}, \bibinfo {author} {\bibfnamefont {R.}~\bibnamefont
  {Roiban}}, \bibinfo {author} {\bibfnamefont {M.~S.}\ \bibnamefont {Ruf}},
  \bibinfo {author} {\bibfnamefont {C.-H.}\ \bibnamefont {Shen}}, \bibinfo
  {author} {\bibfnamefont {M.~P.}\ \bibnamefont {Solon}},\ and\ \bibinfo
  {author} {\bibfnamefont {M.}~\bibnamefont {Zeng}},\ }\bibfield  {title}
  {\bibinfo {title} {{Scattering Amplitudes and Conservative Binary Dynamics at
  ${\cal O}(G^4)$}},\ }\href {https://doi.org/10.1103/PhysRevLett.126.171601}
  {\bibfield  {journal} {\bibinfo  {journal} {Phys. Rev. Lett.}\ }\textbf
  {\bibinfo {volume} {126}},\ \bibinfo {pages} {171601} (\bibinfo {year}
  {2021})},\ \Eprint {https://arxiv.org/abs/2101.07254} {arXiv:2101.07254
  [hep-th]} \BibitemShut {NoStop}%
\bibitem [{\citenamefont {Bern}\ \emph {et~al.}(2022)\citenamefont {Bern},
  \citenamefont {Parra-Martinez}, \citenamefont {Roiban}, \citenamefont {Ruf},
  \citenamefont {Shen}, \citenamefont {Solon},\ and\ \citenamefont
  {Zeng}}]{Bern:2021yeh}%
  \BibitemOpen
  \bibfield  {author} {\bibinfo {author} {\bibfnamefont {Z.}~\bibnamefont
  {Bern}}, \bibinfo {author} {\bibfnamefont {J.}~\bibnamefont
  {Parra-Martinez}}, \bibinfo {author} {\bibfnamefont {R.}~\bibnamefont
  {Roiban}}, \bibinfo {author} {\bibfnamefont {M.~S.}\ \bibnamefont {Ruf}},
  \bibinfo {author} {\bibfnamefont {C.-H.}\ \bibnamefont {Shen}}, \bibinfo
  {author} {\bibfnamefont {M.~P.}\ \bibnamefont {Solon}},\ and\ \bibinfo
  {author} {\bibfnamefont {M.}~\bibnamefont {Zeng}},\ }\bibfield  {title}
  {\bibinfo {title} {{Scattering Amplitudes, the Tail Effect, and Conservative
  Binary Dynamics at ${\cal O}(G^4)$}},\ }\href
  {https://doi.org/10.1103/PhysRevLett.128.161103} {\bibfield  {journal}
  {\bibinfo  {journal} {Phys. Rev. Lett.}\ }\textbf {\bibinfo {volume} {128}},\
  \bibinfo {pages} {161103} (\bibinfo {year} {2022})},\ \Eprint
  {https://arxiv.org/abs/2112.10750} {arXiv:2112.10750 [hep-th]} \BibitemShut
  {NoStop}%
\bibitem [{\citenamefont {Dlapa}\ \emph {et~al.}(2022)\citenamefont {Dlapa},
  \citenamefont {K\"alin}, \citenamefont {Liu},\ and\ \citenamefont
  {Porto}}]{Dlapa:2021vgp}%
  \BibitemOpen
  \bibfield  {author} {\bibinfo {author} {\bibfnamefont {C.}~\bibnamefont
  {Dlapa}}, \bibinfo {author} {\bibfnamefont {G.}~\bibnamefont {K\"alin}},
  \bibinfo {author} {\bibfnamefont {Z.}~\bibnamefont {Liu}},\ and\ \bibinfo
  {author} {\bibfnamefont {R.~A.}\ \bibnamefont {Porto}},\ }\bibfield  {title}
  {\bibinfo {title} {{Conservative Dynamics of Binary Systems at Fourth
  Post-Minkowskian Order in the Large-Eccentricity Expansion}},\ }\href
  {https://doi.org/10.1103/PhysRevLett.128.161104} {\bibfield  {journal}
  {\bibinfo  {journal} {Phys. Rev. Lett.}\ }\textbf {\bibinfo {volume} {128}},\
  \bibinfo {pages} {161104} (\bibinfo {year} {2022})},\ \Eprint
  {https://arxiv.org/abs/2112.11296} {arXiv:2112.11296 [hep-th]} \BibitemShut
  {NoStop}%
\bibitem [{\citenamefont {Driesse}\ \emph {et~al.}(2024)\citenamefont
  {Driesse}, \citenamefont {Jakobsen}, \citenamefont {Mogull}, \citenamefont
  {Plefka}, \citenamefont {Sauer},\ and\ \citenamefont
  {Usovitsch}}]{Driesse:2024xad}%
  \BibitemOpen
  \bibfield  {author} {\bibinfo {author} {\bibfnamefont {M.}~\bibnamefont
  {Driesse}}, \bibinfo {author} {\bibfnamefont {G.~U.}\ \bibnamefont
  {Jakobsen}}, \bibinfo {author} {\bibfnamefont {G.}~\bibnamefont {Mogull}},
  \bibinfo {author} {\bibfnamefont {J.}~\bibnamefont {Plefka}}, \bibinfo
  {author} {\bibfnamefont {B.}~\bibnamefont {Sauer}},\ and\ \bibinfo {author}
  {\bibfnamefont {J.}~\bibnamefont {Usovitsch}},\ }\bibfield  {title} {\bibinfo
  {title} {{Conservative Black Hole Scattering at Fifth Post-Minkowskian and
  First Self-Force Order}},\ }\href
  {https://doi.org/10.1103/PhysRevLett.132.241402} {\bibfield  {journal}
  {\bibinfo  {journal} {Phys. Rev. Lett.}\ }\textbf {\bibinfo {volume} {132}},\
  \bibinfo {pages} {241402} (\bibinfo {year} {2024})},\ \Eprint
  {https://arxiv.org/abs/2403.07781} {arXiv:2403.07781 [hep-th]} \BibitemShut
  {NoStop}%
\bibitem [{\citenamefont {Driesse}\ \emph {et~al.}(2026)\citenamefont
  {Driesse}, \citenamefont {Jakobsen}, \citenamefont {Mogull}, \citenamefont
  {Nega}, \citenamefont {Plefka}, \citenamefont {Sauer},\ and\ \citenamefont
  {Usovitsch}}]{Driesse:2026qiz}%
  \BibitemOpen
  \bibfield  {author} {\bibinfo {author} {\bibfnamefont {M.}~\bibnamefont
  {Driesse}}, \bibinfo {author} {\bibfnamefont {G.~U.}\ \bibnamefont
  {Jakobsen}}, \bibinfo {author} {\bibfnamefont {G.}~\bibnamefont {Mogull}},
  \bibinfo {author} {\bibfnamefont {C.}~\bibnamefont {Nega}}, \bibinfo {author}
  {\bibfnamefont {J.}~\bibnamefont {Plefka}}, \bibinfo {author} {\bibfnamefont
  {B.}~\bibnamefont {Sauer}},\ and\ \bibinfo {author} {\bibfnamefont
  {J.}~\bibnamefont {Usovitsch}},\ }\bibfield  {title} {\bibinfo {title}
  {{Conservative Black Hole Scattering at Fifth Post-Minkowskian and Second
  Self-Force Order}},\ }\href {https://doi.org/10.1103/4dvk-nglx} {\bibfield
  {journal} {\bibinfo  {journal} {Phys. Rev. Lett.}\ }\textbf {\bibinfo
  {volume} {137}},\ \bibinfo {pages} {081402} (\bibinfo {year} {2026})},\
  \Eprint {https://arxiv.org/abs/2601.16256} {arXiv:2601.16256 [hep-th]}
  \BibitemShut {NoStop}%
\bibitem [{\citenamefont {Bern}\ \emph {et~al.}(2026)\citenamefont {Bern},
  \citenamefont {Herrmann}, \citenamefont {Roiban}, \citenamefont {Ruf},
  \citenamefont {Smirnov}, \citenamefont {Smith},\ and\ \citenamefont
  {Zeng}}]{Bern:2025zno}%
  \BibitemOpen
  \bibfield  {author} {\bibinfo {author} {\bibfnamefont {Z.}~\bibnamefont
  {Bern}}, \bibinfo {author} {\bibfnamefont {E.}~\bibnamefont {Herrmann}},
  \bibinfo {author} {\bibfnamefont {R.}~\bibnamefont {Roiban}}, \bibinfo
  {author} {\bibfnamefont {M.~S.}\ \bibnamefont {Ruf}}, \bibinfo {author}
  {\bibfnamefont {A.~V.}\ \bibnamefont {Smirnov}}, \bibinfo {author}
  {\bibfnamefont {S.}~\bibnamefont {Smith}},\ and\ \bibinfo {author}
  {\bibfnamefont {M.}~\bibnamefont {Zeng}},\ }\bibfield  {title} {\bibinfo
  {title} {{Scattering Amplitudes and Conservative Binary Dynamics at ${\cal
  O}(G^5)$ without Self-Force Truncation}},\ }\href
  {https://doi.org/10.1103/zjcp-ssrw} {\bibfield  {journal} {\bibinfo
  {journal} {Phys. Rev. Lett.}\ }\textbf {\bibinfo {volume} {137}},\ \bibinfo
  {pages} {021402} (\bibinfo {year} {2026})},\ \Eprint
  {https://arxiv.org/abs/2512.23654} {arXiv:2512.23654 [hep-th]} \BibitemShut
  {NoStop}%
\bibitem [{\citenamefont {Jakobsen}\ \emph
  {et~al.}(2023{\natexlab{b}})\citenamefont {Jakobsen}, \citenamefont {Mogull},
  \citenamefont {Plefka}, \citenamefont {Sauer},\ and\ \citenamefont
  {Xu}}]{Jakobsen:2023ndj}%
  \BibitemOpen
  \bibfield  {author} {\bibinfo {author} {\bibfnamefont {G.~U.}\ \bibnamefont
  {Jakobsen}}, \bibinfo {author} {\bibfnamefont {G.}~\bibnamefont {Mogull}},
  \bibinfo {author} {\bibfnamefont {J.}~\bibnamefont {Plefka}}, \bibinfo
  {author} {\bibfnamefont {B.}~\bibnamefont {Sauer}},\ and\ \bibinfo {author}
  {\bibfnamefont {Y.}~\bibnamefont {Xu}},\ }\bibfield  {title} {\bibinfo
  {title} {{Conservative Scattering of Spinning Black Holes at Fourth
  Post-Minkowskian Order}},\ }\href
  {https://doi.org/10.1103/PhysRevLett.131.151401} {\bibfield  {journal}
  {\bibinfo  {journal} {Phys. Rev. Lett.}\ }\textbf {\bibinfo {volume} {131}},\
  \bibinfo {pages} {151401} (\bibinfo {year} {2023}{\natexlab{b}})},\ \Eprint
  {https://arxiv.org/abs/2306.01714} {arXiv:2306.01714 [hep-th]} \BibitemShut
  {NoStop}%
\bibitem [{\citenamefont {Herrmann}\ \emph {et~al.}(2021)\citenamefont
  {Herrmann}, \citenamefont {Parra-Martinez}, \citenamefont {Ruf},\ and\
  \citenamefont {Zeng}}]{Herrmann:2021lqe}%
  \BibitemOpen
  \bibfield  {author} {\bibinfo {author} {\bibfnamefont {E.}~\bibnamefont
  {Herrmann}}, \bibinfo {author} {\bibfnamefont {J.}~\bibnamefont
  {Parra-Martinez}}, \bibinfo {author} {\bibfnamefont {M.~S.}\ \bibnamefont
  {Ruf}},\ and\ \bibinfo {author} {\bibfnamefont {M.}~\bibnamefont {Zeng}},\
  }\bibfield  {title} {\bibinfo {title} {{Gravitational Bremsstrahlung from
  Reverse Unitarity}},\ }\href {https://doi.org/10.1103/PhysRevLett.126.201602}
  {\bibfield  {journal} {\bibinfo  {journal} {Phys. Rev. Lett.}\ }\textbf
  {\bibinfo {volume} {126}},\ \bibinfo {pages} {201602} (\bibinfo {year}
  {2021})},\ \Eprint {https://arxiv.org/abs/2101.07255} {arXiv:2101.07255
  [hep-th]} \BibitemShut {NoStop}%
\bibitem [{\citenamefont {Di~Vecchia}\ \emph {et~al.}(2021)\citenamefont
  {Di~Vecchia}, \citenamefont {Heissenberg}, \citenamefont {Russo},\ and\
  \citenamefont {Veneziano}}]{DiVecchia:2021bdo}%
  \BibitemOpen
  \bibfield  {author} {\bibinfo {author} {\bibfnamefont {P.}~\bibnamefont
  {Di~Vecchia}}, \bibinfo {author} {\bibfnamefont {C.}~\bibnamefont
  {Heissenberg}}, \bibinfo {author} {\bibfnamefont {R.}~\bibnamefont {Russo}},\
  and\ \bibinfo {author} {\bibfnamefont {G.}~\bibnamefont {Veneziano}},\
  }\bibfield  {title} {\bibinfo {title} {{The eikonal approach to gravitational
  scattering and radiation at ${\cal O}(G^3)$}},\ }\href
  {https://doi.org/10.1007/JHEP07(2021)169} {\bibfield  {journal} {\bibinfo
  {journal} {J. High Energy Phys.}\ }\textbf {\bibinfo {volume} {07}}\bibfield
  {number} {\bibinfo  {number} { (2021)},\ \bibinfo {pages} {169}},\ }\Eprint
  {https://arxiv.org/abs/2104.03256} {arXiv:2104.03256 [hep-th]} \BibitemShut
  {NoStop}%
\bibitem [{\citenamefont {Dlapa}\ \emph {et~al.}(2023)\citenamefont {Dlapa},
  \citenamefont {K{\"a}lin}, \citenamefont {Liu}, \citenamefont {Neef},\ and\
  \citenamefont {Porto}}]{Dlapa:2022lmu}%
  \BibitemOpen
  \bibfield  {author} {\bibinfo {author} {\bibfnamefont {C.}~\bibnamefont
  {Dlapa}}, \bibinfo {author} {\bibfnamefont {G.}~\bibnamefont {K{\"a}lin}},
  \bibinfo {author} {\bibfnamefont {Z.}~\bibnamefont {Liu}}, \bibinfo {author}
  {\bibfnamefont {J.}~\bibnamefont {Neef}},\ and\ \bibinfo {author}
  {\bibfnamefont {R.~A.}\ \bibnamefont {Porto}},\ }\bibfield  {title} {\bibinfo
  {title} {{Radiation Reaction and Gravitational Waves at Fourth
  Post-Minkowskian Order}},\ }\href
  {https://doi.org/10.1103/PhysRevLett.130.101401} {\bibfield  {journal}
  {\bibinfo  {journal} {Phys. Rev. Lett.}\ }\textbf {\bibinfo {volume} {130}},\
  \bibinfo {pages} {101401} (\bibinfo {year} {2023})},\ \Eprint
  {https://arxiv.org/abs/2210.05541} {arXiv:2210.05541 [hep-th]} \BibitemShut
  {NoStop}%
\bibitem [{\citenamefont {Driesse}\ \emph {et~al.}(2025)\citenamefont
  {Driesse}, \citenamefont {Jakobsen}, \citenamefont {Klemm}, \citenamefont
  {Mogull}, \citenamefont {Nega}, \citenamefont {Plefka}, \citenamefont
  {Sauer},\ and\ \citenamefont {Usovitsch}}]{Driesse:2024feo}%
  \BibitemOpen
  \bibfield  {author} {\bibinfo {author} {\bibfnamefont {M.}~\bibnamefont
  {Driesse}}, \bibinfo {author} {\bibfnamefont {G.~U.}\ \bibnamefont
  {Jakobsen}}, \bibinfo {author} {\bibfnamefont {A.}~\bibnamefont {Klemm}},
  \bibinfo {author} {\bibfnamefont {G.}~\bibnamefont {Mogull}}, \bibinfo
  {author} {\bibfnamefont {C.}~\bibnamefont {Nega}}, \bibinfo {author}
  {\bibfnamefont {J.}~\bibnamefont {Plefka}}, \bibinfo {author} {\bibfnamefont
  {B.}~\bibnamefont {Sauer}},\ and\ \bibinfo {author} {\bibfnamefont
  {J.}~\bibnamefont {Usovitsch}},\ }\bibfield  {title} {\bibinfo {title}
  {{Emergence of Calabi-Yau manifolds in high-precision black-hole
  scattering}},\ }\href {https://doi.org/10.1038/s41586-025-08984-2} {\bibfield
   {journal} {\bibinfo  {journal} {Nature}\ }\textbf {\bibinfo {volume}
  {641}},\ \bibinfo {pages} {603} (\bibinfo {year} {2025})},\ \Eprint
  {https://arxiv.org/abs/2411.11846} {arXiv:2411.11846 [hep-th]} \BibitemShut
  {NoStop}%
\bibitem [{\citenamefont {Di~Vecchia}\ \emph {et~al.}(2022)\citenamefont
  {Di~Vecchia}, \citenamefont {Heissenberg},\ and\ \citenamefont
  {Russo}}]{DiVecchia:2022owy}%
  \BibitemOpen
  \bibfield  {author} {\bibinfo {author} {\bibfnamefont {P.}~\bibnamefont
  {Di~Vecchia}}, \bibinfo {author} {\bibfnamefont {C.}~\bibnamefont
  {Heissenberg}},\ and\ \bibinfo {author} {\bibfnamefont {R.}~\bibnamefont
  {Russo}},\ }\bibfield  {title} {\bibinfo {title} {{Angular momentum of
  zero-frequency gravitons}},\ }\href {https://doi.org/10.1007/JHEP08(2022)172}
  {\bibfield  {journal} {\bibinfo  {journal} {J. High Energy Phys.}\ }\textbf
  {\bibinfo {volume} {08}}\bibfield  {number} {\bibinfo  {number} { (2022)},\
  \bibinfo {pages} {172}},\ }\Eprint {https://arxiv.org/abs/2203.11915}
  {arXiv:2203.11915 [hep-th]} \BibitemShut {NoStop}%
\bibitem [{\citenamefont {Veneziano}\ and\ \citenamefont
  {Vilkovisky}(2022)}]{Veneziano:2022zwh}%
  \BibitemOpen
  \bibfield  {author} {\bibinfo {author} {\bibfnamefont {G.}~\bibnamefont
  {Veneziano}}\ and\ \bibinfo {author} {\bibfnamefont {G.~A.}\ \bibnamefont
  {Vilkovisky}},\ }\bibfield  {title} {\bibinfo {title} {{Angular momentum loss
  in gravitational scattering, radiation reaction, and the Bondi gauge
  ambiguity}},\ }\href {https://doi.org/10.1016/j.physletb.2022.137419}
  {\bibfield  {journal} {\bibinfo  {journal} {Phys. Lett. B}\ }\textbf
  {\bibinfo {volume} {834}},\ \bibinfo {pages} {137419} (\bibinfo {year}
  {2022})},\ \Eprint {https://arxiv.org/abs/2201.11607} {arXiv:2201.11607
  [gr-qc]} \BibitemShut {NoStop}%
\bibitem [{\citenamefont {Riva}\ \emph {et~al.}(2023)\citenamefont {Riva},
  \citenamefont {Vernizzi},\ and\ \citenamefont {Wong}}]{Riva:2023xxm}%
  \BibitemOpen
  \bibfield  {author} {\bibinfo {author} {\bibfnamefont {M.~M.}\ \bibnamefont
  {Riva}}, \bibinfo {author} {\bibfnamefont {F.}~\bibnamefont {Vernizzi}},\
  and\ \bibinfo {author} {\bibfnamefont {L.~K.}\ \bibnamefont {Wong}},\
  }\bibfield  {title} {\bibinfo {title} {{Angular momentum balance in
  gravitational two-body scattering: Flux, memory, and supertranslation
  invariance}},\ }\href {https://doi.org/10.1103/PhysRevD.108.104052}
  {\bibfield  {journal} {\bibinfo  {journal} {Phys. Rev. D}\ }\textbf {\bibinfo
  {volume} {108}},\ \bibinfo {pages} {104052} (\bibinfo {year} {2023})},\
  \Eprint {https://arxiv.org/abs/2302.09065} {arXiv:2302.09065 [gr-qc]}
  \BibitemShut {NoStop}%
\bibitem [{\citenamefont {Di~Vecchia}\ \emph {et~al.}(2023)\citenamefont
  {Di~Vecchia}, \citenamefont {Heissenberg}, \citenamefont {Russo},\ and\
  \citenamefont {Veneziano}}]{DiVecchia:2022piu}%
  \BibitemOpen
  \bibfield  {author} {\bibinfo {author} {\bibfnamefont {P.}~\bibnamefont
  {Di~Vecchia}}, \bibinfo {author} {\bibfnamefont {C.}~\bibnamefont
  {Heissenberg}}, \bibinfo {author} {\bibfnamefont {R.}~\bibnamefont {Russo}},\
  and\ \bibinfo {author} {\bibfnamefont {G.}~\bibnamefont {Veneziano}},\
  }\bibfield  {title} {\bibinfo {title} {{Classical gravitational observables
  from the Eikonal operator}},\ }\href
  {https://doi.org/10.1016/j.physletb.2023.138049} {\bibfield  {journal}
  {\bibinfo  {journal} {Phys. Lett. B}\ }\textbf {\bibinfo {volume} {843}},\
  \bibinfo {pages} {138049} (\bibinfo {year} {2023})},\ \Eprint
  {https://arxiv.org/abs/2210.12118} {arXiv:2210.12118 [hep-th]} \BibitemShut
  {NoStop}%
\bibitem [{\citenamefont {Georgoudis}\ \emph {et~al.}(2026)\citenamefont
  {Georgoudis}, \citenamefont {Heissenberg}, \citenamefont {Mogull},\ and\
  \citenamefont {Russo}}]{Georgoudis:2026jlo}%
  \BibitemOpen
  \bibfield  {author} {\bibinfo {author} {\bibfnamefont {A.}~\bibnamefont
  {Georgoudis}}, \bibinfo {author} {\bibfnamefont {C.}~\bibnamefont
  {Heissenberg}}, \bibinfo {author} {\bibfnamefont {G.}~\bibnamefont
  {Mogull}},\ and\ \bibinfo {author} {\bibfnamefont {R.}~\bibnamefont
  {Russo}},\ }\href@noop {} {\bibinfo {title} {{Angular Momentum Loss at Fourth
  Post-Minkowskian Order}}} (\bibinfo {year} {2026}),\ \Eprint
  {https://arxiv.org/abs/2610.24072} {arXiv:2610.24072 [hep-th]} \BibitemShut
  {NoStop}%
\bibitem [{\citenamefont {Bohnenblust}\ \emph {et~al.}(2026)\citenamefont
  {Bohnenblust}, \citenamefont {Jordan~Eriksen}, \citenamefont {Jakobsen},
  \citenamefont {Stoldt},\ and\ \citenamefont
  {Yanovets}}]{Bohnenblust:2026mal}%
  \BibitemOpen
  \bibfield  {author} {\bibinfo {author} {\bibfnamefont {L.}~\bibnamefont
  {Bohnenblust}}, \bibinfo {author} {\bibfnamefont {C.}~\bibnamefont
  {Jordan~Eriksen}}, \bibinfo {author} {\bibfnamefont {G.~U.}\ \bibnamefont
  {Jakobsen}}, \bibinfo {author} {\bibfnamefont {K.}~\bibnamefont {Stoldt}},\
  and\ \bibinfo {author} {\bibfnamefont {A.}~\bibnamefont {Yanovets}},\
  }\href@noop {} {\bibinfo {title} {{Mechanical angular momentum loss at
  $\mathcal{O}(G^4)$ from static and radiative gravitons}}} (\bibinfo {year}
  {2026}),\ \Eprint {https://arxiv.org/abs/2610.26822} {arXiv:2610.26822
  [hep-th]} \BibitemShut {NoStop}%
\bibitem [{\citenamefont {Heissenberg}(2025)}]{Heissenberg:2025ocy}%
  \BibitemOpen
  \bibfield  {author} {\bibinfo {author} {\bibfnamefont {C.}~\bibnamefont
  {Heissenberg}},\ }\bibfield  {title} {\bibinfo {title} {{Radiation-reaction
  and angular momentum loss at $\mathcal{O}(G^4)$}},\ }\href
  {https://doi.org/10.1103/xz14-87q7} {\bibfield  {journal} {\bibinfo
  {journal} {Phys. Rev. D}\ }\textbf {\bibinfo {volume} {111}},\ \bibinfo
  {pages} {126012} (\bibinfo {year} {2025})},\ \Eprint
  {https://arxiv.org/abs/2501.02904} {arXiv:2501.02904 [hep-th]} \BibitemShut
  {NoStop}%
\bibitem [{\citenamefont {Heissenberg}(2023)}]{Heissenberg:2023uvo}%
  \BibitemOpen
  \bibfield  {author} {\bibinfo {author} {\bibfnamefont {C.}~\bibnamefont
  {Heissenberg}},\ }\bibfield  {title} {\bibinfo {title} {{Angular momentum
  loss due to spin-orbit effects in the post-Minkowskian expansion}},\ }\href
  {https://doi.org/10.1103/PhysRevD.108.106003} {\bibfield  {journal} {\bibinfo
   {journal} {Phys. Rev. D}\ }\textbf {\bibinfo {volume} {108}},\ \bibinfo
  {pages} {106003} (\bibinfo {year} {2023})},\ \Eprint
  {https://arxiv.org/abs/2308.11470} {arXiv:2308.11470 [hep-th]} \BibitemShut
  {NoStop}%
\bibitem [{\citenamefont {Zhu}(2026)}]{Zhu:ZenodoKerr}%
  \BibitemOpen
  \bibfield  {author} {\bibinfo {author} {\bibfnamefont {B.}~\bibnamefont
  {Zhu}},\ }\href {https://doi.org/10.5281/zenodo.22970268} {\bibinfo {title}
  {{Angular-Momentum Loss and Radiated Lorentz Charge in Kerr Scattering at
  Quadratic Spin}}},\ \bibinfo {howpublished} {Zenodo preprint,
  \href{https://doi.org/10.5281/zenodo.22970268}{doi:10.5281/zenodo.22970268}}
  (\bibinfo {year} {2026})\BibitemShut {NoStop}%
\bibitem [{\citenamefont {Bini}\ and\ \citenamefont
  {Di~Russo}(2026)}]{Bini:2026spin2}%
  \BibitemOpen
  \bibfield  {author} {\bibinfo {author} {\bibfnamefont {D.}~\bibnamefont
  {Bini}}\ and\ \bibinfo {author} {\bibfnamefont {G.}~\bibnamefont
  {Di~Russo}},\ }\bibfield  {title} {\bibinfo {title} {{Radiative losses from
  unbound orbits at quadratic order in spin from multipolar-post-Minkowskian
  formalism}},\ }\href {https://doi.org/10.1103/wljs-s2px} {\bibfield
  {journal} {\bibinfo  {journal} {Phys. Rev. D}\ }\textbf {\bibinfo {volume}
  {114}},\ \bibinfo {pages} {044093} (\bibinfo {year} {2026})},\ \Eprint
  {https://arxiv.org/abs/2609.20185} {arXiv:2609.20185 [gr-qc]} \BibitemShut
  {NoStop}%
\bibitem [{\citenamefont {Jakobsen}\ and\ \citenamefont
  {Stoldt}(2026)}]{Jakobsen:2026ayw}%
  \BibitemOpen
  \bibfield  {author} {\bibinfo {author} {\bibfnamefont {G.~U.}\ \bibnamefont
  {Jakobsen}}\ and\ \bibinfo {author} {\bibfnamefont {K.}~\bibnamefont
  {Stoldt}},\ }\bibfield  {title} {\bibinfo {title} {{Runway to dissipation of
  angular momentum via worldline quantum field theory}},\ }\href
  {https://doi.org/10.1103/lx72-nz9r} {\bibfield  {journal} {\bibinfo
  {journal} {Phys. Rev. D}\ }\textbf {\bibinfo {volume} {114}},\ \bibinfo
  {pages} {064020} (\bibinfo {year} {2026})},\ \Eprint
  {https://arxiv.org/abs/2605.12214} {arXiv:2605.12214 [hep-th]} \BibitemShut
  {NoStop}%
\bibitem [{\citenamefont {Alessio}\ and\ \citenamefont
  {Di~Vecchia}(2022)}]{Alessio:2022rr}%
  \BibitemOpen
  \bibfield  {author} {\bibinfo {author} {\bibfnamefont {F.}~\bibnamefont
  {Alessio}}\ and\ \bibinfo {author} {\bibfnamefont {P.}~\bibnamefont
  {Di~Vecchia}},\ }\bibfield  {title} {\bibinfo {title} {{Radiation reaction
  for spinning black-hole scattering}},\ }\href
  {https://doi.org/10.1016/j.physletb.2022.137258} {\bibfield  {journal}
  {\bibinfo  {journal} {Phys. Lett. B}\ }\textbf {\bibinfo {volume} {832}},\
  \bibinfo {pages} {137258} (\bibinfo {year} {2022})},\ \Eprint
  {https://arxiv.org/abs/2203.13272} {arXiv:2203.13272 [hep-th]} \BibitemShut
  {NoStop}%
\bibitem [{\citenamefont {Alessio}\ \emph {et~al.}(2025)\citenamefont
  {Alessio}, \citenamefont {Gonzo},\ and\ \citenamefont
  {Shi}}]{Alessio:2025flu}%
  \BibitemOpen
  \bibfield  {author} {\bibinfo {author} {\bibfnamefont {F.}~\bibnamefont
  {Alessio}}, \bibinfo {author} {\bibfnamefont {R.}~\bibnamefont {Gonzo}},\
  and\ \bibinfo {author} {\bibfnamefont {C.}~\bibnamefont {Shi}},\ }\bibfield
  {title} {\bibinfo {title} {{Dirac brackets for classical radiative
  observables}},\ }\href {https://doi.org/10.1103/ykgq-jqd5} {\bibfield
  {journal} {\bibinfo  {journal} {Phys. Rev. D}\ }\textbf {\bibinfo {volume}
  {112}},\ \bibinfo {pages} {104060} (\bibinfo {year} {2025})},\ \Eprint
  {https://arxiv.org/abs/2506.03249} {arXiv:2506.03249 [hep-th]} \BibitemShut
  {NoStop}%
\bibitem [{\citenamefont {Jakobsen}\ \emph
  {et~al.}(2022{\natexlab{a}})\citenamefont {Jakobsen}, \citenamefont {Mogull},
  \citenamefont {Plefka},\ and\ \citenamefont {Steinhoff}}]{Jakobsen:2021lvp}%
  \BibitemOpen
  \bibfield  {author} {\bibinfo {author} {\bibfnamefont {G.~U.}\ \bibnamefont
  {Jakobsen}}, \bibinfo {author} {\bibfnamefont {G.}~\bibnamefont {Mogull}},
  \bibinfo {author} {\bibfnamefont {J.}~\bibnamefont {Plefka}},\ and\ \bibinfo
  {author} {\bibfnamefont {J.}~\bibnamefont {Steinhoff}},\ }\bibfield  {title}
  {\bibinfo {title} {{Gravitational Bremsstrahlung and Hidden Supersymmetry of
  Spinning Bodies}},\ }\href {https://doi.org/10.1103/PhysRevLett.128.011101}
  {\bibfield  {journal} {\bibinfo  {journal} {Phys. Rev. Lett.}\ }\textbf
  {\bibinfo {volume} {128}},\ \bibinfo {pages} {011101} (\bibinfo {year}
  {2022}{\natexlab{a}})},\ \Eprint {https://arxiv.org/abs/2106.10256}
  {arXiv:2106.10256 [hep-th]} \BibitemShut {NoStop}%
\bibitem [{\citenamefont {Jakobsen}\ \emph
  {et~al.}(2022{\natexlab{b}})\citenamefont {Jakobsen}, \citenamefont {Mogull},
  \citenamefont {Plefka},\ and\ \citenamefont {Steinhoff}}]{Jakobsen:2021zvh}%
  \BibitemOpen
  \bibfield  {author} {\bibinfo {author} {\bibfnamefont {G.~U.}\ \bibnamefont
  {Jakobsen}}, \bibinfo {author} {\bibfnamefont {G.}~\bibnamefont {Mogull}},
  \bibinfo {author} {\bibfnamefont {J.}~\bibnamefont {Plefka}},\ and\ \bibinfo
  {author} {\bibfnamefont {J.}~\bibnamefont {Steinhoff}},\ }\bibfield  {title}
  {\bibinfo {title} {{SUSY in the sky with gravitons}},\ }\href
  {https://doi.org/10.1007/JHEP01(2022)027} {\bibfield  {journal} {\bibinfo
  {journal} {J. High Energy Phys.}\ }\textbf {\bibinfo {volume} {01}}\bibfield
  {number} {\bibinfo  {number} { (2022)},\ \bibinfo {pages} {027}},\ }\Eprint
  {https://arxiv.org/abs/2109.04465} {arXiv:2109.04465 [hep-th]} \BibitemShut
  {NoStop}%
\bibitem [{\citenamefont {Jakobsen}\ and\ \citenamefont
  {Mogull}(2022)}]{Jakobsen:2022fcj}%
  \BibitemOpen
  \bibfield  {author} {\bibinfo {author} {\bibfnamefont {G.~U.}\ \bibnamefont
  {Jakobsen}}\ and\ \bibinfo {author} {\bibfnamefont {G.}~\bibnamefont
  {Mogull}},\ }\bibfield  {title} {\bibinfo {title} {{Conservative and
  Radiative Dynamics of Spinning Bodies at Third Post-Minkowskian Order Using
  Worldline Quantum Field Theory}},\ }\href
  {https://doi.org/10.1103/PhysRevLett.128.141102} {\bibfield  {journal}
  {\bibinfo  {journal} {Phys. Rev. Lett.}\ }\textbf {\bibinfo {volume} {128}},\
  \bibinfo {pages} {141102} (\bibinfo {year} {2022})},\ \Eprint
  {https://arxiv.org/abs/2201.07778} {arXiv:2201.07778 [hep-th]} \BibitemShut
  {NoStop}%
\bibitem [{\citenamefont {Levi}\ and\ \citenamefont
  {Steinhoff}(2015)}]{Levi:2015msa}%
  \BibitemOpen
  \bibfield  {author} {\bibinfo {author} {\bibfnamefont {M.}~\bibnamefont
  {Levi}}\ and\ \bibinfo {author} {\bibfnamefont {J.}~\bibnamefont
  {Steinhoff}},\ }\bibfield  {title} {\bibinfo {title} {{Spinning gravitating
  objects in the effective field theory in the post-Newtonian scheme}},\ }\href
  {https://doi.org/10.1007/JHEP09(2015)219} {\bibfield  {journal} {\bibinfo
  {journal} {J. High Energy Phys.}\ }\textbf {\bibinfo {volume} {09}}\bibfield
  {number} {\bibinfo  {number} { (2015)},\ \bibinfo {pages} {219}},\ }\Eprint
  {https://arxiv.org/abs/1501.04956} {arXiv:1501.04956 [gr-qc]} \BibitemShut
  {NoStop}%
\bibitem [{\citenamefont {Laarakkers}\ and\ \citenamefont
  {Poisson}(1999)}]{Laarakkers:1997hb}%
  \BibitemOpen
  \bibfield  {author} {\bibinfo {author} {\bibfnamefont {W.~G.}\ \bibnamefont
  {Laarakkers}}\ and\ \bibinfo {author} {\bibfnamefont {E.}~\bibnamefont
  {Poisson}},\ }\bibfield  {title} {\bibinfo {title} {{Quadrupole moments of
  rotating neutron stars}},\ }\href {https://doi.org/10.1086/306732} {\bibfield
   {journal} {\bibinfo  {journal} {Astrophys. J.}\ }\textbf {\bibinfo {volume}
  {512}},\ \bibinfo {pages} {282} (\bibinfo {year} {1999})},\ \Eprint
  {https://arxiv.org/abs/gr-qc/9709033} {arXiv:gr-qc/9709033} \BibitemShut
  {NoStop}%
\bibitem [{\citenamefont {Pappas}\ and\ \citenamefont
  {Apostolatos}(2012)}]{Pappas:2012ns}%
  \BibitemOpen
  \bibfield  {author} {\bibinfo {author} {\bibfnamefont {G.}~\bibnamefont
  {Pappas}}\ and\ \bibinfo {author} {\bibfnamefont {T.~A.}\ \bibnamefont
  {Apostolatos}},\ }\bibfield  {title} {\bibinfo {title} {{Revising the
  multipole moments of numerical spacetimes, and its consequences}},\ }\href
  {https://doi.org/10.1103/PhysRevLett.108.231104} {\bibfield  {journal}
  {\bibinfo  {journal} {Phys. Rev. Lett.}\ }\textbf {\bibinfo {volume} {108}},\
  \bibinfo {pages} {231104} (\bibinfo {year} {2012})},\ \Eprint
  {https://arxiv.org/abs/1201.6067} {arXiv:1201.6067 [gr-qc]} \BibitemShut
  {NoStop}%
\bibitem [{\citenamefont {Kim}\ \emph {et~al.}(2022)\citenamefont {Kim},
  \citenamefont {Levi},\ and\ \citenamefont {Yin}}]{Kim:2021rfj}%
  \BibitemOpen
  \bibfield  {author} {\bibinfo {author} {\bibfnamefont {J.-W.}\ \bibnamefont
  {Kim}}, \bibinfo {author} {\bibfnamefont {M.}~\bibnamefont {Levi}},\ and\
  \bibinfo {author} {\bibfnamefont {Z.}~\bibnamefont {Yin}},\ }\bibfield
  {title} {\bibinfo {title} {{Quadratic-in-spin interactions at fifth
  post-Newtonian order probe new physics}},\ }\href
  {https://doi.org/10.1016/j.physletb.2022.137410} {\bibfield  {journal}
  {\bibinfo  {journal} {Phys. Lett. B}\ }\textbf {\bibinfo {volume} {834}},\
  \bibinfo {pages} {137410} (\bibinfo {year} {2022})},\ \Eprint
  {https://arxiv.org/abs/2112.01509} {arXiv:2112.01509 [hep-th]} \BibitemShut
  {NoStop}%
\bibitem [{\citenamefont {Bautista}\ \emph {et~al.}(2026)\citenamefont
  {Bautista}, \citenamefont {Driesse}, \citenamefont {Haddad},\ and\
  \citenamefont {Jakobsen}}]{Bautista:2026iji}%
  \BibitemOpen
  \bibfield  {author} {\bibinfo {author} {\bibfnamefont {Y.~F.}\ \bibnamefont
  {Bautista}}, \bibinfo {author} {\bibfnamefont {M.}~\bibnamefont {Driesse}},
  \bibinfo {author} {\bibfnamefont {K.}~\bibnamefont {Haddad}},\ and\ \bibinfo
  {author} {\bibfnamefont {G.~U.}\ \bibnamefont {Jakobsen}},\ }\href@noop {}
  {\bibinfo {title} {{A Kerr-black-hole worldline action to
  $\mathcal{O}(G^5)$}}} (\bibinfo {year} {2026}),\ \Eprint
  {https://arxiv.org/abs/2611.31377} {arXiv:2611.31377 [hep-th]} \BibitemShut
  {NoStop}%
\bibitem [{\citenamefont {Cheung}\ and\ \citenamefont
  {Solon}(2020)}]{Cheung:2020sdj}%
  \BibitemOpen
  \bibfield  {author} {\bibinfo {author} {\bibfnamefont {C.}~\bibnamefont
  {Cheung}}\ and\ \bibinfo {author} {\bibfnamefont {M.~P.}\ \bibnamefont
  {Solon}},\ }\bibfield  {title} {\bibinfo {title} {{Tidal Effects in the
  Post-Minkowskian Expansion}},\ }\href
  {https://doi.org/10.1103/PhysRevLett.125.191601} {\bibfield  {journal}
  {\bibinfo  {journal} {Phys. Rev. Lett.}\ }\textbf {\bibinfo {volume} {125}},\
  \bibinfo {pages} {191601} (\bibinfo {year} {2020})},\ \Eprint
  {https://arxiv.org/abs/2006.06665} {arXiv:2006.06665 [hep-th]} \BibitemShut
  {NoStop}%
\bibitem [{\citenamefont {Jakobsen}\ \emph {et~al.}(2024)\citenamefont
  {Jakobsen}, \citenamefont {Mogull}, \citenamefont {Plefka},\ and\
  \citenamefont {Sauer}}]{Jakobsen:2023pvx}%
  \BibitemOpen
  \bibfield  {author} {\bibinfo {author} {\bibfnamefont {G.~U.}\ \bibnamefont
  {Jakobsen}}, \bibinfo {author} {\bibfnamefont {G.}~\bibnamefont {Mogull}},
  \bibinfo {author} {\bibfnamefont {J.}~\bibnamefont {Plefka}},\ and\ \bibinfo
  {author} {\bibfnamefont {B.}~\bibnamefont {Sauer}},\ }\bibfield  {title}
  {\bibinfo {title} {{Tidal effects and renormalization at fourth
  post-Minkowskian order}},\ }\href
  {https://doi.org/10.1103/PhysRevD.109.L041504} {\bibfield  {journal}
  {\bibinfo  {journal} {Phys. Rev. D}\ }\textbf {\bibinfo {volume} {109}},\
  \bibinfo {pages} {L041504} (\bibinfo {year} {2024})},\ \Eprint
  {https://arxiv.org/abs/2312.00719} {arXiv:2312.00719 [hep-th]} \BibitemShut
  {NoStop}%
\bibitem [{\citenamefont {Saketh}\ \emph {et~al.}(2024)\citenamefont {Saketh},
  \citenamefont {Zhou},\ and\ \citenamefont {Ivanov}}]{Saketh:2023bul}%
  \BibitemOpen
  \bibfield  {author} {\bibinfo {author} {\bibfnamefont {M.~V.~S.}\
  \bibnamefont {Saketh}}, \bibinfo {author} {\bibfnamefont {Z.}~\bibnamefont
  {Zhou}},\ and\ \bibinfo {author} {\bibfnamefont {M.~M.}\ \bibnamefont
  {Ivanov}},\ }\bibfield  {title} {\bibinfo {title} {{Dynamical tidal response
  of Kerr black holes from scattering amplitudes}},\ }\href
  {https://doi.org/10.1103/PhysRevD.109.064058} {\bibfield  {journal} {\bibinfo
   {journal} {Phys. Rev. D}\ }\textbf {\bibinfo {volume} {109}},\ \bibinfo
  {pages} {064058} (\bibinfo {year} {2024})},\ \Eprint
  {https://arxiv.org/abs/2307.10391} {arXiv:2307.10391 [hep-th]} \BibitemShut
  {NoStop}%
\bibitem [{\citenamefont {Jakobsen}\ \emph
  {et~al.}(2022{\natexlab{c}})\citenamefont {Jakobsen}, \citenamefont {Mogull},
  \citenamefont {Plefka},\ and\ \citenamefont {Sauer}}]{Jakobsen:2022psy}%
  \BibitemOpen
  \bibfield  {author} {\bibinfo {author} {\bibfnamefont {G.~U.}\ \bibnamefont
  {Jakobsen}}, \bibinfo {author} {\bibfnamefont {G.}~\bibnamefont {Mogull}},
  \bibinfo {author} {\bibfnamefont {J.}~\bibnamefont {Plefka}},\ and\ \bibinfo
  {author} {\bibfnamefont {B.}~\bibnamefont {Sauer}},\ }\bibfield  {title}
  {\bibinfo {title} {{All things retarded: radiation-reaction in worldline
  quantum field theory}},\ }\href {https://doi.org/10.1007/JHEP10(2022)128}
  {\bibfield  {journal} {\bibinfo  {journal} {J. High Energy Phys.}\ }\textbf
  {\bibinfo {volume} {10}}\bibfield  {number} {\bibinfo  {number} { (2022)},\
  \bibinfo {pages} {128}},\ }\Eprint {https://arxiv.org/abs/2207.00569}
  {arXiv:2207.00569 [hep-th]} \BibitemShut {NoStop}%
\bibitem [{\citenamefont {Kotikov}(1991)}]{Kotikov:1990kg}%
  \BibitemOpen
  \bibfield  {author} {\bibinfo {author} {\bibfnamefont {A.~V.}\ \bibnamefont
  {Kotikov}},\ }\bibfield  {title} {\bibinfo {title} {{Differential equations
  method: New technique for massive Feynman diagrams calculation}},\
  }\href@noop {} {\bibfield  {journal} {\bibinfo  {journal} {Phys. Lett. B}\
  }\textbf {\bibinfo {volume} {254}},\ \bibinfo {pages} {158} (\bibinfo {year}
  {1991})}\BibitemShut {NoStop}%
\bibitem [{\citenamefont {Henn}(2013)}]{Henn:2013pwa}%
  \BibitemOpen
  \bibfield  {author} {\bibinfo {author} {\bibfnamefont {J.~M.}\ \bibnamefont
  {Henn}},\ }\bibfield  {title} {\bibinfo {title} {{Multiloop integrals in
  dimensional regularization made simple}},\ }\href
  {https://doi.org/10.1103/PhysRevLett.110.251601} {\bibfield  {journal}
  {\bibinfo  {journal} {Phys. Rev. Lett.}\ }\textbf {\bibinfo {volume} {110}},\
  \bibinfo {pages} {251601} (\bibinfo {year} {2013})},\ \Eprint
  {https://arxiv.org/abs/1304.1806} {arXiv:1304.1806 [hep-th]} \BibitemShut
  {NoStop}%
\bibitem [{\citenamefont {Beneke}\ and\ \citenamefont
  {Smirnov}(1998)}]{Beneke:1997zp}%
  \BibitemOpen
  \bibfield  {author} {\bibinfo {author} {\bibfnamefont {M.}~\bibnamefont
  {Beneke}}\ and\ \bibinfo {author} {\bibfnamefont {V.~A.}\ \bibnamefont
  {Smirnov}},\ }\bibfield  {title} {\bibinfo {title} {{Asymptotic expansion of
  Feynman integrals near threshold}},\ }\href
  {https://doi.org/10.1016/S0550-3213(98)00138-2} {\bibfield  {journal}
  {\bibinfo  {journal} {Nucl. Phys. B}\ }\textbf {\bibinfo {volume} {522}},\
  \bibinfo {pages} {321} (\bibinfo {year} {1998})},\ \Eprint
  {https://arxiv.org/abs/hep-ph/9711391} {arXiv:hep-ph/9711391} \BibitemShut
  {NoStop}%
\bibitem [{\citenamefont {Vermaseren}(2000)}]{Vermaseren:2000nd}%
  \BibitemOpen
  \bibfield  {author} {\bibinfo {author} {\bibfnamefont {J.~A.~M.}\
  \bibnamefont {Vermaseren}},\ }\href@noop {} {\bibinfo {title} {{New features
  of FORM}}} (\bibinfo {year} {2000}),\ \Eprint
  {https://arxiv.org/abs/math-ph/0010025} {arXiv:math-ph/0010025} \BibitemShut
  {NoStop}%
\bibitem [{\citenamefont {Ruijl}\ \emph {et~al.}(2017)\citenamefont {Ruijl},
  \citenamefont {Ueda},\ and\ \citenamefont {Vermaseren}}]{Ruijl:2017dtg}%
  \BibitemOpen
  \bibfield  {author} {\bibinfo {author} {\bibfnamefont {B.}~\bibnamefont
  {Ruijl}}, \bibinfo {author} {\bibfnamefont {T.}~\bibnamefont {Ueda}},\ and\
  \bibinfo {author} {\bibfnamefont {J.}~\bibnamefont {Vermaseren}},\
  }\href@noop {} {\bibinfo {title} {{FORM version 4.2}}} (\bibinfo {year}
  {2017}),\ \Eprint {https://arxiv.org/abs/1707.06453} {arXiv:1707.06453
  [hep-ph]} \BibitemShut {NoStop}%
\bibitem [{\citenamefont {Chetyrkin}\ and\ \citenamefont
  {Tkachov}(1981)}]{Chetyrkin:1981qh}%
  \BibitemOpen
  \bibfield  {author} {\bibinfo {author} {\bibfnamefont {K.~G.}\ \bibnamefont
  {Chetyrkin}}\ and\ \bibinfo {author} {\bibfnamefont {F.~V.}\ \bibnamefont
  {Tkachov}},\ }\bibfield  {title} {\bibinfo {title} {{Integration by parts:
  The algorithm to calculate $\beta$-functions in 4 loops}},\ }\href
  {https://doi.org/10.1016/0550-3213(81)90199-1} {\bibfield  {journal}
  {\bibinfo  {journal} {Nucl. Phys. B}\ }\textbf {\bibinfo {volume} {192}},\
  \bibinfo {pages} {159} (\bibinfo {year} {1981})}\BibitemShut {NoStop}%
\bibitem [{\citenamefont {Laporta}(2000)}]{Laporta:2000dsw}%
  \BibitemOpen
  \bibfield  {author} {\bibinfo {author} {\bibfnamefont {S.}~\bibnamefont
  {Laporta}},\ }\bibfield  {title} {\bibinfo {title} {{High-precision
  calculation of multiloop Feynman integrals by difference equations}},\ }\href
  {https://doi.org/10.1142/S0217751X00002159} {\bibfield  {journal} {\bibinfo
  {journal} {Int. J. Mod. Phys. A}\ }\textbf {\bibinfo {volume} {15}},\
  \bibinfo {pages} {5087} (\bibinfo {year} {2000})},\ \Eprint
  {https://arxiv.org/abs/hep-ph/0102033} {arXiv:hep-ph/0102033} \BibitemShut
  {NoStop}%
\bibitem [{\citenamefont {Klappert}\ \emph
  {et~al.}(2021{\natexlab{a}})\citenamefont {Klappert}, \citenamefont {Lange},
  \citenamefont {Maierh{\"o}fer},\ and\ \citenamefont
  {Usovitsch}}]{Klappert:2020nbg}%
  \BibitemOpen
  \bibfield  {author} {\bibinfo {author} {\bibfnamefont {J.}~\bibnamefont
  {Klappert}}, \bibinfo {author} {\bibfnamefont {F.}~\bibnamefont {Lange}},
  \bibinfo {author} {\bibfnamefont {P.}~\bibnamefont {Maierh{\"o}fer}},\ and\
  \bibinfo {author} {\bibfnamefont {J.}~\bibnamefont {Usovitsch}},\ }\bibfield
  {title} {\bibinfo {title} {{Integral reduction with Kira 2.0 and finite field
  methods}},\ }\href {https://doi.org/10.1016/j.cpc.2021.108024} {\bibfield
  {journal} {\bibinfo  {journal} {Comput. Phys. Commun.}\ }\textbf {\bibinfo
  {volume} {266}},\ \bibinfo {pages} {108024} (\bibinfo {year}
  {2021}{\natexlab{a}})},\ \Eprint {https://arxiv.org/abs/2008.06494}
  {arXiv:2008.06494 [hep-ph]} \BibitemShut {NoStop}%
\bibitem [{\citenamefont {Lange}\ \emph {et~al.}(2026)\citenamefont {Lange},
  \citenamefont {Usovitsch},\ and\ \citenamefont {Wu}}]{Lange:2025fba}%
  \BibitemOpen
  \bibfield  {author} {\bibinfo {author} {\bibfnamefont {F.}~\bibnamefont
  {Lange}}, \bibinfo {author} {\bibfnamefont {J.}~\bibnamefont {Usovitsch}},\
  and\ \bibinfo {author} {\bibfnamefont {Z.}~\bibnamefont {Wu}},\ }\bibfield
  {title} {\bibinfo {title} {{Kira 3: integral reduction with efficient seeding
  and optimized equation selection}},\ }\href
  {https://doi.org/10.1016/j.cpc.2025.109999} {\bibfield  {journal} {\bibinfo
  {journal} {Comput. Phys. Commun.}\ }\textbf {\bibinfo {volume} {322}},\
  \bibinfo {pages} {109999} (\bibinfo {year} {2026})},\ \Eprint
  {https://arxiv.org/abs/2505.20197} {arXiv:2505.20197 [hep-ph]} \BibitemShut
  {NoStop}%
\bibitem [{\citenamefont {Klappert}\ and\ \citenamefont
  {Lange}(2020)}]{Klappert:2019emp}%
  \BibitemOpen
  \bibfield  {author} {\bibinfo {author} {\bibfnamefont {J.}~\bibnamefont
  {Klappert}}\ and\ \bibinfo {author} {\bibfnamefont {F.}~\bibnamefont
  {Lange}},\ }\bibfield  {title} {\bibinfo {title} {{Reconstructing rational
  functions with FireFly}},\ }\href {https://doi.org/10.1016/j.cpc.2019.106951}
  {\bibfield  {journal} {\bibinfo  {journal} {Comput. Phys. Commun.}\ }\textbf
  {\bibinfo {volume} {247}},\ \bibinfo {pages} {106951} (\bibinfo {year}
  {2020})},\ \Eprint {https://arxiv.org/abs/1904.00009} {arXiv:1904.00009
  [cs.SC]} \BibitemShut {NoStop}%
\bibitem [{\citenamefont {Klappert}\ \emph
  {et~al.}(2021{\natexlab{b}})\citenamefont {Klappert}, \citenamefont {Klein},\
  and\ \citenamefont {Lange}}]{Klappert:2020aqs}%
  \BibitemOpen
  \bibfield  {author} {\bibinfo {author} {\bibfnamefont {J.}~\bibnamefont
  {Klappert}}, \bibinfo {author} {\bibfnamefont {S.~Y.}\ \bibnamefont
  {Klein}},\ and\ \bibinfo {author} {\bibfnamefont {F.}~\bibnamefont {Lange}},\
  }\bibfield  {title} {\bibinfo {title} {{Interpolation of dense and sparse
  rational functions and other improvements in FireFly}},\ }\href
  {https://doi.org/10.1016/j.cpc.2021.107968} {\bibfield  {journal} {\bibinfo
  {journal} {Comput. Phys. Commun.}\ }\textbf {\bibinfo {volume} {264}},\
  \bibinfo {pages} {107968} (\bibinfo {year} {2021}{\natexlab{b}})},\ \Eprint
  {https://arxiv.org/abs/2004.01463} {arXiv:2004.01463 [cs.MS]} \BibitemShut
  {NoStop}%
\bibitem [{\citenamefont {Bini}\ \emph {et~al.}(2023)\citenamefont {Bini},
  \citenamefont {Geralico},\ and\ \citenamefont {Rettegno}}]{Bini:2023spin}%
  \BibitemOpen
  \bibfield  {author} {\bibinfo {author} {\bibfnamefont {D.}~\bibnamefont
  {Bini}}, \bibinfo {author} {\bibfnamefont {A.}~\bibnamefont {Geralico}},\
  and\ \bibinfo {author} {\bibfnamefont {P.}~\bibnamefont {Rettegno}},\
  }\bibfield  {title} {\bibinfo {title} {{Spin-orbit contribution to radiative
  losses for spinning binaries with aligned spins}},\ }\href
  {https://doi.org/10.1103/PhysRevD.108.064049} {\bibfield  {journal} {\bibinfo
   {journal} {Phys. Rev. D}\ }\textbf {\bibinfo {volume} {108}},\ \bibinfo
  {pages} {064049} (\bibinfo {year} {2023})},\ \Eprint
  {https://arxiv.org/abs/2307.12670} {arXiv:2307.12670 [gr-qc]} \BibitemShut
  {NoStop}%
\bibitem [{\citenamefont {Riva}\ \emph {et~al.}(2022)\citenamefont {Riva},
  \citenamefont {Vernizzi},\ and\ \citenamefont {Wong}}]{Riva:2022fru}%
  \BibitemOpen
  \bibfield  {author} {\bibinfo {author} {\bibfnamefont {M.~M.}\ \bibnamefont
  {Riva}}, \bibinfo {author} {\bibfnamefont {F.}~\bibnamefont {Vernizzi}},\
  and\ \bibinfo {author} {\bibfnamefont {L.~K.}\ \bibnamefont {Wong}},\
  }\bibfield  {title} {\bibinfo {title} {{Gravitational bremsstrahlung from
  spinning binaries in the post-Minkowskian expansion}},\ }\href
  {https://doi.org/10.1103/PhysRevD.106.044013} {\bibfield  {journal} {\bibinfo
   {journal} {Phys. Rev. D}\ }\textbf {\bibinfo {volume} {106}},\ \bibinfo
  {pages} {044013} (\bibinfo {year} {2022})},\ \Eprint
  {https://arxiv.org/abs/2205.15295} {arXiv:2205.15295 [hep-th]} \BibitemShut
  {NoStop}%
\bibitem [{\citenamefont {Damour}\ \emph {et~al.}(2014)\citenamefont {Damour},
  \citenamefont {Guercilena}, \citenamefont {Hinder}, \citenamefont {Hopper},
  \citenamefont {Nagar},\ and\ \citenamefont {Rezzolla}}]{Damour:2014afa}%
  \BibitemOpen
  \bibfield  {author} {\bibinfo {author} {\bibfnamefont {T.}~\bibnamefont
  {Damour}}, \bibinfo {author} {\bibfnamefont {F.}~\bibnamefont {Guercilena}},
  \bibinfo {author} {\bibfnamefont {I.}~\bibnamefont {Hinder}}, \bibinfo
  {author} {\bibfnamefont {S.}~\bibnamefont {Hopper}}, \bibinfo {author}
  {\bibfnamefont {A.}~\bibnamefont {Nagar}},\ and\ \bibinfo {author}
  {\bibfnamefont {L.}~\bibnamefont {Rezzolla}},\ }\bibfield  {title} {\bibinfo
  {title} {{Strong-Field Scattering of Two Black Holes: Numerics Versus
  Analytics}},\ }\href {https://doi.org/10.1103/PhysRevD.89.081503} {\bibfield
  {journal} {\bibinfo  {journal} {Phys. Rev. D}\ }\textbf {\bibinfo {volume}
  {89}},\ \bibinfo {pages} {081503} (\bibinfo {year} {2014})},\ \Eprint
  {https://arxiv.org/abs/1402.7307} {arXiv:1402.7307 [gr-qc]} \BibitemShut
  {NoStop}%
\bibitem [{\citenamefont {Buonanno}\ \emph
  {et~al.}(2024{\natexlab{b}})\citenamefont {Buonanno}, \citenamefont
  {Jakobsen},\ and\ \citenamefont {Mogull}}]{Buonanno:2024vkx}%
  \BibitemOpen
  \bibfield  {author} {\bibinfo {author} {\bibfnamefont {A.}~\bibnamefont
  {Buonanno}}, \bibinfo {author} {\bibfnamefont {G.~U.}\ \bibnamefont
  {Jakobsen}},\ and\ \bibinfo {author} {\bibfnamefont {G.}~\bibnamefont
  {Mogull}},\ }\bibfield  {title} {\bibinfo {title} {{Post-Minkowskian theory
  meets the spinning effective-one-body approach for two-body scattering}},\
  }\href {https://doi.org/10.1103/PhysRevD.110.044038} {\bibfield  {journal}
  {\bibinfo  {journal} {Phys. Rev. D}\ }\textbf {\bibinfo {volume} {110}},\
  \bibinfo {pages} {044038} (\bibinfo {year} {2024}{\natexlab{b}})},\ \Eprint
  {https://arxiv.org/abs/2402.12342} {arXiv:2402.12342 [gr-qc]} \BibitemShut
  {NoStop}%
\bibitem [{\citenamefont {Kidder}(1995)}]{Kidder:1995zr}%
  \BibitemOpen
  \bibfield  {author} {\bibinfo {author} {\bibfnamefont {L.~E.}\ \bibnamefont
  {Kidder}},\ }\bibfield  {title} {\bibinfo {title} {{Coalescing binary systems
  of compact objects to postNewtonian 5/2 order. 5. Spin effects}},\ }\href
  {https://doi.org/10.1103/PhysRevD.52.821} {\bibfield  {journal} {\bibinfo
  {journal} {Phys. Rev. D}\ }\textbf {\bibinfo {volume} {52}},\ \bibinfo
  {pages} {821} (\bibinfo {year} {1995})},\ \Eprint
  {https://arxiv.org/abs/gr-qc/9506022} {arXiv:gr-qc/9506022} \BibitemShut
  {NoStop}%
\end{thebibliography}%

\clearpage 
\raggedbottom
\onecolumngrid
\section*{End Matter}
\twocolumngrid

\emhead{A}{Low-velocity limit}
With $\mu=m_1m_2/M$ and
\begin{equation}
\begin{gathered}
\mathsf S=\frac{m_1a_1+m_2a_2}{Mb},\qquad\mathsf D=\frac{(m_1-m_2)(a_2-a_1)}{Mb},\\
\mathsf P=\frac{(a_1+a_2)^2-\CE{1}a_1^2-\CE{2}a_2^2}{b^2},\qquad\mathsf Q=\frac{(a_1-a_2)^2}{b^2},
\end{gathered}
\end{equation}
the leading low-velocity terms are
\begin{align}
\Jrad{4}={}&\frac{16\mu^2M^3}{45\,b^3v^2}\big[99+462\mathsf P+6\mathsf Q\nonumber\\
&\qquad\qquad-(1438\mathsf S+656\mathsf D)v\big],\nonumber\\
\Erad{4}={}&\frac{32\mu^2M^3}{225\,b^4v}\big[245+998\mathsf P+30\mathsf Q\nonumber\\
&\qquad\qquad-(2644\mathsf S+1276\mathsf D)v\big].
\label{eq:lowv}
\end{align}
They fix the orders $v^{-2}$, $v^{-1}$, $v^{-2}$ of the spinless, linear-spin and quadratic-spin parts of $\Jrad{4}$, and $v^{-1}$, $v^0$, $v^{-1}$ of those of $\Erad{4}$. They follow from the leading mass-quadrupole, spin-orbit~\cite{Kidder:1995zr}, spin-spin~\cite{Kidder:1995zr,Poisson:1997ha} and spin-current fluxes integrated along the scattering hyperbola, with the leading spin-orbit correction of the orbit and of its turning point.

\begin{figure*}[t]
\includegraphics[width=0.92\textwidth]{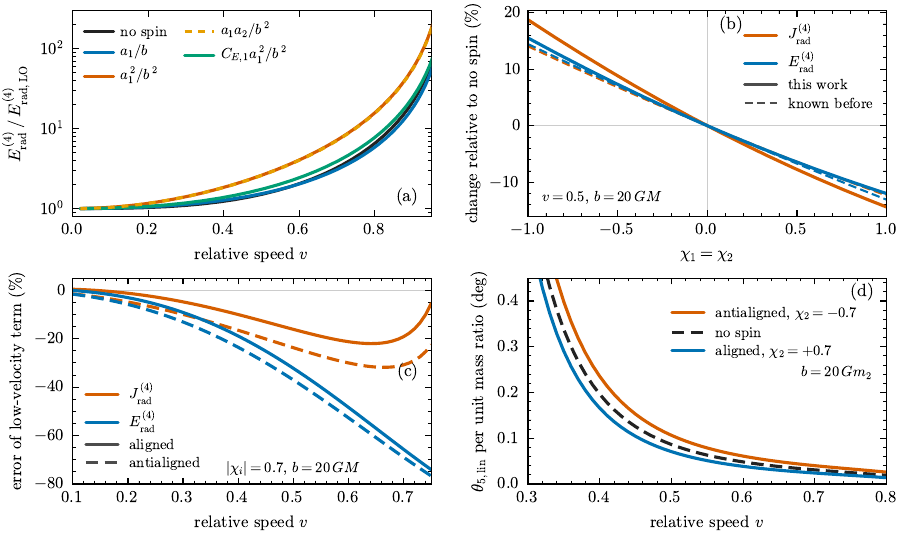}
\caption{(a) As Fig.~\ref{fig:jrad}(a), for $E_{\rm rad}$. (b) Change of the $G^4$ coefficients of both losses relative to no spin, for equal-mass Kerr black holes at $v=0.5$ and $b=20\,GM$; dashed: with the parts unknown before this work replaced by the leading terms of Eq.~\eqref{eq:lowv}. (c) Error of the leading low-velocity terms of Eq.~\eqref{eq:lowv} for the spin-dependent part of each coefficient, for $|\chi_i|=0.7$ and $b=20\,GM$. (d) Fifth-order angle linear in the losses, Eq.~\eqref{eq:lin5}, per unit mass ratio, for a light nonspinning body passing a Kerr black hole at $b=20\,Gm_2$.}
\label{fig:illus}
\end{figure*}

\emhead{B}{Fifth-order linear response}
Writing $\theta_n$, $J_n$ and $E_n$ for the coefficients of $G^n$ in the conservative angle and the two losses, respectively, and $\theta_{n,J}=\partial\theta_n/\partial J$, $\theta_{n,E}=\partial\theta_n/\partial E$, Eq.~\eqref{eq:linresp} gives
\begin{align}
\theta_{5,\mathrm{lin}}=-\frac12\Big[&\theta_{1,J}J_4+\theta_{2,J}J_3+\theta_{3,J}J_2\nonumber\\
&+\theta_{1,E}E_4+\theta_{2,E}E_3\Big]_{S^{\leq2}}.
\label{eq:lin5}
\end{align}
Only $J_4$ and $E_4$ are new inputs; $J_3$ through quadratic spin is that of Ref.~\cite{PRL1}.

\emhead{C}{Closed forms}
The losses are sums over the eight spin structures
\begin{equation}
S\in\big\{1,\ \hat a_1,\ \hat a_2,\ \hat a_1^2,\ \hat a_1\hat a_2,\ \hat a_2^2,\ \CE{1}\hat a_1^2,\ \CE{2}\hat a_2^2\big\}.
\label{eq:structures}
\end{equation}
With $\nu=m_1m_2/M^2$ and $\delta=(m_2-m_1)/M$, so that $E=M\sqrt{1+2\nu(\sigma-1)}$, the three mass monomials of each structure combine into
\begin{align}
E\,\Erad{4}&=\frac{M^6\nu^2}{b^4}\sum_S S\,\big[e^S_0+\delta\,e^S_1+\nu\,e^S_2\big],\nonumber\\
\ELdyn&=\frac{M^6\nu^2}{b^3}\sum_S S\,\big[\ell^S_0+\delta\,\ell^S_1+\nu\,\ell^S_2\big],\nonumber\\
E\,J^{(4)}_{\rm stat}&=\frac{M^6\nu^2}{b^3}\sum_S S\,\big[s^S_0+\delta\,s^S_1+\nu\,s^S_2\big],
\label{eq:closed}
\end{align}
where the sums run over the set~\eqref{eq:structures}, $\ELdyn$ is the dynamical loss of $EL$ and $J^{(4)}_{\rm stat}$ is the static part of $\Jrad{4}$. With $(EL)^{(4)}_{\rm loss}=\ELdyn+E\,J^{(4)}_{\rm stat}$, Eq.~\eqref{eq:Jconv} reads
\begin{equation}
\Jrad{4}=\frac{\ELdyn}{E}+J^{(4)}_{\rm stat}+\Big(a_1+a_2-\frac{J}{E}\Big)\Erad{4},
\label{eq:Jclosed}
\end{equation}
truncated at total spin degree two. Let $\mathcal Q_{a,c}$ be the coefficient of $m_1^am_2^c$, summed over R and RR. Then, for $f=e,\ell,s$,
\begin{equation}
\begin{gathered}
f_0=\tfrac12\big(\mathcal Q_{2,4}+\mathcal Q_{4,2}\big),\qquad f_1=\tfrac12\big(\mathcal Q_{2,4}-\mathcal Q_{4,2}\big),\\
f_2=\mathcal Q_{3,3}-\mathcal Q_{2,4}-\mathcal Q_{4,2},
\end{gathered}
\end{equation}
and each function has the form
\begin{equation}
f^S_j(\sigma)=\sum_{i=1}^{6}\big[A_i(\sigma)+k\,B_i(\sigma)\big]F_i(\sigma),
\label{eq:fform}
\end{equation}
with rational functions $A_i$, $B_i$ and the $F_i$ of Eq.~\eqref{eq:basis}. The static functions $s^S_j$ involve only $F_{1,2,3}$. Exchanging the bodies maps $\hat a_1\leftrightarrow\hat a_2$, $\CE{1}\leftrightarrow\CE{2}$ and $\delta\to-\delta$: exchanged structures have equal $f_0$ and $f_2$ and opposite $f_1$, and $f_1$ vanishes for $S=1$ and $\hat a_1\hat a_2$. This leaves 39 independent functions, 13 each for $e$, $\ell$ and $s$. The shortest is the $\delta$-odd static function of the non-Kerr quadrupole,
\begin{align}
s_1^{\CE{1}\hat a_1^2}={}&\frac{16\,(214\sigma^4-223\sigma^2+44)}{105\,k^4}\nonumber\\
&\times\big[3\sigma(2\sigma^2-3)F_2-(5\sigma^2-8)\big].
\end{align}
The functions $e^S_j$ and $\ell^S_j$ are much longer; these, along with $s^S_j$, are listed in the \texttt{anc} files. Table~\ref{tab:bench} gives values for checking an implementation.

\begin{table}[h]
\sisetup{group-digits=false}
\caption{Coefficients of five spin structures in $\Erad{4}$, $\Jrad{4}$ and its static part at $\sigma=5/4$ ($v=0.6$) and equal masses, in units $M=b=1$. The ancillary files give 20 digits, also for unequal masses.}
\label{tab:bench}
\begin{tabular*}{\columnwidth}{@{\extracolsep{\fill}}l S[table-format=-3.5] S[table-format=-3.5] S[table-format=-1.6]@{}}
\toprule
$S$ & {$\Erad{4}$} & {$\Jrad{4}$} & {$J^{(4)}_{\rm stat}$}\\
\midrule
$1$ & 7.42903 & 8.95652 & -4.44842\\
$\hat a_1$ & -23.8509 & -36.0124 & 5.12238\\
$\hat a_1^2$ & 61.7011 & 100.042 & -0.247408\\
$\hat a_1\hat a_2$ & 115.225 & 195.676 & 1.73046\\
$\CE{1}\hat a_1^2$ & -35.9265 & -63.0709 & 0.451655\\
\bottomrule
\end{tabular*}
\end{table}

\emhead{D}{Illustrations}
Figure~\ref{fig:illus} gives further views of the results. Panel (a) is the energy counterpart of Fig.~\ref{fig:jrad}(a): the coefficients grow monotonically relative to their low-velocity terms. Panels (b) and (c) are for equal-mass Kerr black holes with $\chi_1=\chi_2$ at $b=20\,GM$. Panel (b) shows the change of the $G^4$ losses with spin at $v=0.5$. Before this work the spin dependence of $\Jrad{4}$ was known only at low velocity~\cite{Bini:2023spin,Bini:2026spin2}, and that of $\Erad{4}$ exactly at linear order~\cite{Jakobsen:2023hig} and at low velocity at quadratic order~\cite{Bini:2026spin2}; the dashed curves use the corresponding leading terms of Eq.~\eqref{eq:lowv}, written in $v$. Written in $k=\sigma v$, they differ at relative order $v^2$ and, in panel (b), lie further from the exact curves, so the choice of $v$ does not overstate the difference. Panel (c) shows the error of these leading terms for the spin-dependent part of each loss at $|\chi_i|=0.7$; for the energy, the linear-spin part was already known exactly. Panel (d) shows the angle of Eq.~\eqref{eq:lin5} for a light nonspinning body passing a Kerr black hole with $|\chi_2|=0.7$ at $b=20\,Gm_2$.

\end{document}